\documentclass[aps,pra,epsf,superscriptaddress,amsmath,amssymb,amsfonts,twocolumn,showpacs,nofootinbib]{revtex4-1}
\usepackage{overpic}
\usepackage{graphicx}
\usepackage{epsfig}
\usepackage{dcolumn}
\usepackage{bm}
\usepackage{braket}
\usepackage{amsmath}
\usepackage{mathtools}
\usepackage{graphicx,color,xcolor}
\usepackage{hyperref}
\newcommand{\abs}[1]{\left| #1 \right|}
\usepackage{hyperref}
\usepackage{multirow}
\usepackage{tikz}
\usetikzlibrary{positioning,shapes}

\usepackage[normalem]{ulem} 

\newcounter{fig}

\newcommand\mybar{\kern1pt\rule[-\dp\strutbox]{.8pt}{\baselineskip}\kern1pt}

\usepackage[breakable, theorems, skins]{tcolorbox}
\tcbset{enhanced}

\usepackage{xcolor}
\usepackage{hyperref}
\hypersetup{
    colorlinks=true,
    linkcolor=cyan,
    urlcolor=cyan,
    citecolor=cyan
}

\begin{document}

\title{Existence, stability and dynamics of droplet-gas phases in two dimensions}
\author{F. Bristy}
\affiliation{Department of Physics and LAMOR, Missouri University of Science and Technology, Rolla, MO 65409, USA}
\author{R. Caywood}
\affiliation{Department of Mathematics and Statistics and Computational
Science Research Center, San Diego State University, San Diego, CA 92182-7720, USA}
\author{G.A.~Bougas}
\affiliation{Department of Physics and LAMOR, Missouri University of Science and Technology, Rolla, MO 65409, USA}
\author{E.G.~Charalampidis}
\affiliation{Department of Mathematics and Statistics and Computational
Science Research Center, San Diego State University, San Diego, CA 92182-7720, USA}
\author{S.I.~Mistakidis}
\affiliation{Department of Physics and LAMOR, Missouri University of Science and Technology, Rolla, MO 65409, USA}
\date{\today}

\begin{abstract}

We explore the existence, spectral stability, and dynamics of particle- and interaction-imbalanced two-component droplets in two spatial dimensions, within the extended Gross-Pitaevskii framework, 
including Lee-Huang-Yang quantum corrections.%
~A continuous transition from 
two-component droplets to composite droplet-gas configurations occurs upon tuning the intercomponent particle imbalance, 
in agreement with analytical estimates 
of the chemical potentials and the number of excess atoms.%
~Linear stability analysis 
shows that all examined states are spectrally stable.~However, as 
the atom number decreases, several collective modes cross the particle-emission threshold, rendering self-evaporation energetically accessible.%
~Interestingly, droplet collective modes embedded in the gas-induced quasi-continuum point to 
an additional relaxation channel.%
~The dual self-bound and gaseous 
character of these exotic droplet-gas phases 
is further 
revealed by
their time-of-flight dynamics 
following trap release.%
~After weak-amplitude interaction quenches, 
counterpropagating wavefronts 
emerge at the edges of the droplet cores, emulating radial  Riemann-type problems.%
~Our results pave the way for detecting composite droplet phases and 
probing their non-equilibrium quantum dynamics in forthcoming ultracold-atom experiments. 

\end{abstract}

\maketitle

\section{Introduction}
  
Self-bound quantum droplets are nearly incompressible, liquid-type many-body configurations~\cite{bottcher2020new,luo2021new,mistakidis2023few} that have been observed in ultracold atomic mixtures~\cite{cabrera2018quantum,cheiney2018bright,semeghini2018self,d2019observation,Guo_2021,Cavicchioli,zhang2026two}, dipolar gases~\cite{schmitt2016self,chomaz2016quantum,chomaz2022dipolar} and polar molecules~\cite{zhang2026observation,bigagli2024observation,Jung_static_2026}, representing a remarkable manifestation of the stabilizing role of quantum fluctuations.%
~These beyond-mean-field corrections depend crucially on the system's  dimensionality~\cite{petrov2016ultradilute,Zin_quantum_2018,pelayo2025phases,Ilg_crossover_2018} and effective interaction range~\cite{schutzhold2006mean}.%
~They are conventionally modeled by the leading-order Lee-Huang-Yang (LHY) contribution~\cite{lee1957eigenvalues} and are incorporated into a suitable extended Gross-Pitaevskii equation (eGPE)~\cite{petrov2015quantum,petrov2016ultradilute,englezos2025multicomponent}; 
see also Refs.~\cite{parisi2019liquid,mistakidis2021formation,Hu_beyond_LHY,Korda_QMC} for beyond-LHY phenomena.%
~In short-range-interacting atomic mixtures, which we consider herein, the species density ratio dictates the nature of the droplet components.%
~Indeed, if this ratio is fixed to 
that between the intracomponent interaction strengths, the 
two components behave identically, thereby enabling an effective single-component description with enhanced  stability; otherwise, genuine two-component droplet states may emerge~\cite{petrov2015quantum,petrov2016ultradilute}.%
~We note that the single-component scenario has been extensively investigated across dimensions, unveiling, among others, the transition from Gaussian to flat-top phases~\cite{astrakharchik2018dynamics}, 
collective excitation
spectra~\cite{tylutki2020collective}, surface tension~\cite{ferioli2019collisions}, elastic moduli~\cite{Zhao_bulk_modulus,zhang2026elastic} and different aspects of their non-equilibrium response~\cite{li2026fast,bristy2026radial,das2026collective}.%
~Further studies have demonstrated the coexistence of droplets with nonlinear states, 
including solitons~\cite{katsimiga2023solitary}, 
vortices~\cite{li2018two,tengstrand2019rotating,Bougas_vortex_drops}, 
rogue waves~\cite{chandramouli2025rogue}, and kinks~\cite{kartashov2022spinor,Mistakidis_kinkdrop,otajonov2026front}.  

In contrast, genuinely two-component droplet states that are naturally expected to exhibit richer structural and dynamical properties have received considerably less attention.%
~Related theoretical investigations retaining the full two-component character remain particularly scarce in two spatial dimensions (2D), which is the focus of the present work.~This setting is further motivated by 
the very recent experimental realization of 2D droplets in a two-component atomic mixture, including population-imbalanced configurations~\cite{zhang2026two}.%
~Additionally in the 2D setting, the interplay between mean-field and LHY contributions gives rise to 
an effective logarithmic nonlinearity~\cite{petrov2016ultradilute}, which has also been employed to investigate
trapped stationary states and their spectral stability within a single-component description~\cite{lee2026numericalidentificationstationarystates}.%
~In 1D, previous investigations have addressed the appearance and spectral stability of mixed droplet phases~\cite{Charalampidis_2comp_drops}, the effects of spin-orbit coupling~\cite{Tononi_SOC,gangwar2025interaction,xu2024polarized}, the formation of multipole-excited droplet structures~\cite{Kartashov_multipole} and droplet states in an optical lattice~\cite{Morera_1Dlattice,Valles_1Dlattice}.~In 3D, 
droplet-gas states~\cite{Flynn_imbal_2023,Flynn_trap2023,pelayo2025droplet} and vortices~\cite{Caldara_2comp_vortices,huang2022binary} have been investigated;  
see also Refs.~\cite{Bighin_localization,abdullaev2020bosonic,Sinha_imp_drop,Diplaris_phases_2026} for the influence of impurities immersed in a quantum droplet.%
~The droplet-gas regime, which is of particular interest herein, features a self-bound droplet in the minority component mutually bound to a droplet core in the majority component, while the excess majority atoms form a surrounding gas~\cite{Flynn_imbal_2023,pelayo2025droplet}. 

These remarkable developments, together with the still limited understanding of two-component quantum droplets in 2D, call for addressing several fundamental questions regarding their characteristic properties, spectral stability, and non-equilibrium behavior.~In particular, can mixed droplet-gas phases emerge in this setting, and if so, under which conditions do they remain spectrally stable and self-bound?~How does intercomponent particle imbalance influence their spatial structure, stability, and self-evaporation~\cite{fort2021self}?~Of direct experimental relevance is whether suitable tuning of the interparticle interactions or the spatial scale of the external potential can enhance the gas fraction, thereby facilitating its  detection.~In the same vein, it is also important to explore ways 
of simultaneously probing the droplet and gas components of such exotic phases of matter.~Moreover, key equilibrium properties of two-component droplets remain elusive in 2D, including their saturation densities, the number of excess atoms, and the behavior of the individual chemical potentials with respect to the underlying interaction strengths and population imbalances.%
~In this work, we address these open questions by investigating the existence, spectral stability, and quench dynamics of genuinely two-component quantum droplets in 2D.~We do so  using the appropriate coupled set of eGPEs~\cite{petrov2016ultradilute}, which incorporate the relevant LHY contributions, and considering experimentally accessible interaction parameters associated with Feshbach resonances of $^{39}$K~\cite{semeghini2018self,zhang2026two}. 

In particular, we find that the system accommodates conventional droplet states in each component, 
with nearly identical widths 
but distinct flat-top densities, in the vicinity of the density-locking condition.%
~Importantly, upon deviating from this threshold, we observe the emergence of composite 2D droplet-gas configurations, 
similar to those previously reported in 3D~\cite{Flynn_imbal_2023,pelayo2025droplet}.%
~Here, a droplet state forms in the minority component, while an interaction-dependent number of atoms assembles in a droplet core in the majority component 
through binding 
to the minority atoms.%
~The excess atoms 
occupy a surrounding dilute gaseous background.%
~We demonstrate that the properties of these composite droplet configurations can be tuned by varying the intercomponent population imbalance, the interaction strengths, and the confinement length scale.

~Moreover, we derive analytical estimates for the droplet saturation densities, the number of excess atoms, and the scaling of the individual chemical potentials with atom number.
~These analytical predictions are in excellent agreement with our eGPE computations, particularly regarding the dependence of the chemical potentials on the population imbalance both in the absence and in the presence of  harmonic confinement.%
~Our Bogoliubov-de Gennes (BdG) analysis unveils the spectral stability of the examined configurations, with  distinct collective excitation branches crossing the particle-emission thresholds and thus opening self-evaporation channels.%
~Strikingly, droplet collective excitation branches persist within the quasi-continuum of unbound modes of the surrounding gas, 
suggesting the existence of an additional relaxation channel below the particle-emission threshold of the self-bound component.

To identify experimentally accessible signatures of the coexistence of the self-bound and gaseous fragments, we simulate the time-of-flight (TOF)~\cite{Cavicchioli,zhang2026two} expansion dynamics by switching off a weak harmonic trap.~Our computations reveal that the droplet cores remain intact, while the gaseous segments expand.%
~We derive analytically the expansion rate of the gas fraction based on an effective eGPE incorporating the logarithmic nonlinearity that accounts for the effect of quantum fluctuations, thereby 
generalizing previous mean-field hydrodynamic predictions~\cite{Dalfovo_BEC,kagan1996evolution}.%
~Finally, we argue that quantum droplet configurations offer the ability to naturally emulate matter-wave radial Riemann-type initial conditions~\cite{Hoefer_DSW}.%
~In particular, interaction quenches 
initiate wave breaking at the droplet-gas interface, with spontaneously nucleated density wavefronts propagating both inward through the droplet cores and outward along the
gaseous segment.%
~The former exhibit radial focusing upon reaching the droplet center, whereas the latter, reminiscent of 
dispersive shocks, travel outward through the surrounding gas. 

The present work is organized as follows.%
~We introduce the two-component, 2D droplet setting and the coupled set of eGPEs in Section~\ref{sec:EGPE}, which set the framework for studying the stationary configurations and non-equilibrium dynamics.%
~In Section~\ref{sec:GS}, we analyze the ground-state properties of particle-imbalanced two-component droplet states, including their densities, chemical potentials, and spectral stability.%
~Section~\ref{sec:TOF} explores the expansion dynamics of the mixed droplet-gas configurations upon release of the external confinement, while Section~\ref{sec:int_quench} investigates their non-equilibrium dynamics following an interaction quench.%
~We summarize our findings and discuss future research directions based on our findings in Section~\ref{sec:conclusions}.%
~The numerical methods used for this work 
are detailed in Appendix~\ref{subsec:numerics}.%
~Appendix~\ref{sec:Box} elaborates on the impact of the 
box length and imposed boundary conditions 
on the two-component droplets, while Appendix~\ref{sec:BdG} provides further details on the spectral stability analysis.~Finally, 
the derivation of the expansion rate equation
for the gas fragment is presented in Appendix~\ref{sec:hydro}.

\section{Two-component Bose droplets in two-dimensions}\label{sec:setup}

We consider a homonuclear ($m_1=m_2=m$) Bose-Bose mixture at zero temperature, in the interaction regime where the repulsive intraspecies interactions counterbalance the attractive interspecies couplings, giving rise to droplets~\cite{petrov2015quantum}.%
~Following recent 
experiments~\cite{semeghini2018self,cabrera2018quantum,zhang2026two}, the two components 
correspond to the hyperfine levels $|1\rangle\equiv|F=1,m_F=-1\rangle$ and $|2\rangle\equiv|F=1,m_F=0\rangle$ of $^{39}$K, 
with the droplet regime 
occurring in the vicinity of the intraspecies Feshbach resonance of state $\ket{2}$ at $B=59~\rm{G}$~\cite{semeghini2018self}.

The atoms experience a tight harmonic confinement 
with frequency $\omega_{\perp}/(2\pi) = 50 ~ \rm{kHz}$
in the $z$-direction, which can be achieved by means of accordion optical lattices~\cite{Ville_loading_2017}.%
~This 
forces the atoms to occupy the ground state of the harmonic oscillator in the $z$-direction, and renders the system effectively two-dimensional~\cite{petrov2016ultradilute,Petrov_interatomic_2001}.%
~For our subsequent discussion,
we consider two distinct strategies for confining the mixture in the $x$-$y$ plane.~First, we mainly  
employ (unless stated otherwise) a sufficiently large 2D box of length $L_x=L_y\equiv L = 128 ~ \rm{\mu m}$
to minimize finite-size effects on the droplet cores.%
~This potential can be readily implemented in experiments with digital micromirror devices~\cite{navon2021quantum}.
~In the second scenario, being used primarily for the 
droplet dynamics discussed below, a weak isotropic radial harmonic trap is utilized,  
that is, $V(x,y)=\tfrac12 m\omega^2(x^2+y^2)$, with $\omega/(2\pi) = 14.2 ~\rm{Hz}$.~The trapping frequency is sufficiently small such that $V(x,y) \approx0$ in the region of the droplet cores.

\subsection{Extended Gross-Pitaevskii framework}\label{sec:EGPE}

The stationary and dynamical properties of such a genuinely two-component droplet 
system can be adequately described by the coupled set of eGPEs encompassing the LHY correction~\cite{petrov2016ultradilute,Otajonov_variational_2020,Nikolaou_heterosymmetric_2026,otajonov2022modulational,li2018two}:
\begin{subequations}
\label{eq:egpe_dim}
\begin{align}
i\hbar\frac{\partial\psi_1}{\partial t}={}&\Big[-\frac{\hbar^2}{2m}\nabla^2+V+\sqrt{g_{11}}\Big(\sqrt{g_{11}}|\psi_1|^2-\sqrt{g_{22}}|\psi_2|^2\Big)\nonumber\\
&\quad+\frac{m\,g_{11}}{4\pi\hbar^2}\,\mathcal{K}\ln\!\Big(\frac{\mathcal{K}\,e}{\Delta}\Big)\Big]\psi_1,\\
i\hbar\frac{\partial\psi_2}{\partial t}={}&\Big[-\frac{\hbar^2}{2m}\nabla^2+V-\sqrt{g_{22}}\Big(\sqrt{g_{11}}|\psi_1|^2-\sqrt{g_{22}}|\psi_2|^2\Big)\nonumber\\
&\quad+\frac{m\,g_{22}}{4\pi\hbar^2}\,\mathcal{K}\ln\!\Big(\frac{\mathcal{K}\,e}{\Delta}\Big)\Big]\psi_2.
\end{align}
\end{subequations}
Here, $\nabla^2$ denotes the 2D Laplacian operator in Cartesian coordinates, $V$ represents the box or harmonic potential, $\psi_j$ is the complex-valued 2D eGPE wavefunction of component $j=1,2$, 
and $\mathcal{K} \coloneqq \sum_j g_{jj} \abs{\psi_j}^2$.~Each $\psi_j$ is normalized to the particle number of the respective component, i.e. $N_j\coloneqq \int \abs{\psi_j}^2\,dxdy$, with the total particle number given by $N\coloneqq N_1+N_2$.~The 2D interaction strengths 
are given by $g_{jj} = 4\pi \hbar^2 / ( m \ln(a_{12} \sqrt{a_{11} a_{22}}/a_{jj}^2) )$, where $a_{ij}$ are the corresponding 2D scattering lengths, and
\begin{align}
\Delta = \frac{4\hbar^2 e^{-2\gamma}}{ma_{12} \sqrt{a_{11}a_{22}}} \exp\Big\{ 
-\frac{\ln^2(a_{22}/a_{11})}{2\ln(a_{12}^2 / (a_{11} a_{22}))}\Big\}, 
\label{eq:Delta}
\end{align}
\par\noindent with $\gamma \approx 0.577$ 
denoting the Euler-Mascheroni constant~\cite{abramowitz1964handbook}.~The 2D scattering lengths $a_{ij}$ can be 
tuned either by exploiting 
available Feshbach resonances~\cite{chin2010feshbach} of their 3D counterparts, $a^{(3D)}_{ij}$, or by changing the tight transverse confinement length, i.e., $a_{\perp} = \sqrt{\hbar / (m \omega_{\perp})}$~\cite{Petrov_interatomic_2001,Petrov_Bose_2000}, since 
\begin{equation}
a_{ij}=2e^{-\gamma}a_\perp\sqrt{\frac{\pi}{0.9}}\exp\left\{-\frac{a_\perp\sqrt{\pi}}{a^{(3D)}_{ij}\sqrt{2}}\right\}.
\label{eq:Scattering_length}
\end{equation}

In the thermodynamic limit, the droplet saturation density of each component is given by $n^s_j = \abs{\psi^s_j}^2$.~It can be derived analytically by 
requiring that the respective grand potential energy density of the mixture is minimized and becomes zero~\cite{petrov2016ultradilute}.~The latter condition 
also corresponds to zero pressure, which is a hallmark property of quantum droplets.~These conditions lead to the  
density-ratio locking, i.e. $n_2^s/n_1^s = \alpha = \sqrt{g_{11} / g_{22}} $, with the saturation densities given by $n_1^s = \frac{\Delta e^{-3/2} \alpha}{g_{11} (1+\alpha)}$ and  $n_2^s= \frac{\Delta e^{-3/2} }{g_{22} (1+\alpha)}$, where $\Delta$ is given by Eq.~\eqref{eq:Delta}.

Next, we employ physical units related to the saturation densities of the droplets in order to express  Eqs.~\eqref{eq:egpe_dim} in dimensionless form.%
~Specifically, we measure time, space, and the 2D wavefunctions $\psi_j$, $j=1,2$, in terms of $\hbar e M / \Delta$, $\hbar \sqrt{eM/(m\Delta)}$, and $\sqrt{\Delta/(eg_{jj})}$, respectively.~These yield the following dimensionless coupled set of 2D eGPEs:
\begin{subequations}
\label{eq:egpe_dimless}
\begin{align}
i\frac{\partial\psi_1}{\partial t}={}&-\frac12\nabla^2\psi_1+V\psi_1+M\Big(|\psi_1|^2-\alpha|\psi_2|^2\Big)\psi_1\nonumber\\
&+M\kappa_1\,n\ln(n)\,\psi_1,  \label{eq:egpe_dimless_1}\\
i\frac{\partial\psi_2}{\partial t}={}&-\frac12\nabla^2\psi_2+V\psi_2-M\Big(\frac{|\psi_1|^2}{\alpha}-|\psi_2|^2\Big)\psi_2\nonumber\\
&+M\kappa_2\,n\ln(n)\,\psi_2, \label{eq:egpe_dimless_2}
\end{align}
\end{subequations}
where 
$\kappa_j \coloneqq mg_{jj} / (4\pi \hbar^2)$
denote the renormalized interaction coefficients, $\alpha \coloneqq \sqrt{\kappa_1 / \kappa_2}$ 
sets the effective density-locking ratio, 
and $n\coloneqq |\psi_1|^2+|\psi_2|^2$ corresponds to the total density.~The dimensionless scaling parameter, $M$, is used to reduce the computational cost\footnote{Here, we set $M=70$, however, other choices of $M$ lead to the same physical
results 
upon restoring dimensions.} 
associated with the spatially extended 2D droplet states~\cite{pelayo2025phases}.
~It essentially enhances the density of the gas fraction of the composite droplet configurations discussed in the 
following sections.%
~Note that in these units, the normalization of the two components becomes $\int \abs{\psi_j}^2\,dxdy= 4\pi \kappa_jN_j/M \equiv \tilde{N}_j $, and the saturation density-locking condition is reversed, i.e. $n_1^s/n_2^s = \alpha$.~In what follows, 
all
atom numbers refer to $\tilde{N}_j$, although we drop the tildes for simplicity.~Accordingly, the dimensionless saturation densities read:
\begin{eqnarray}
\label{Eq:Sat_densities}
n^s_1  =   \frac{\alpha}{1+\alpha}  e^{-1/2},~~~\textrm{and}~~~n_2^s =  \frac{1}{1+\alpha} e^{-1/2}. 
\end{eqnarray}
\par\noindent
Unless stated otherwise, we consider interactions corresponding to magnetic fields $B=56.5~\rm{G}$ ($B=54.79~\rm{G}$), leading to $\kappa_1=0.01$ ($\kappa_1=0.01$), $\kappa_2=0.02$ ($\kappa_2=0.01$), and thus $\alpha \approx 0.707$ ($\alpha =1$).%
~In our dimensionless units, the representative dimensionless values $x=300$ and $t=100$ correspond to physical length and time scales of $128 ~\rm{\mu m}$ and $11.2 ~ \rm{ms}$, respectively, which are within reach of recent 2D droplet experiments~\cite{zhang2026two}. 

\begin{figure*}[ht!]
\centering
\includegraphics[width=1\linewidth]{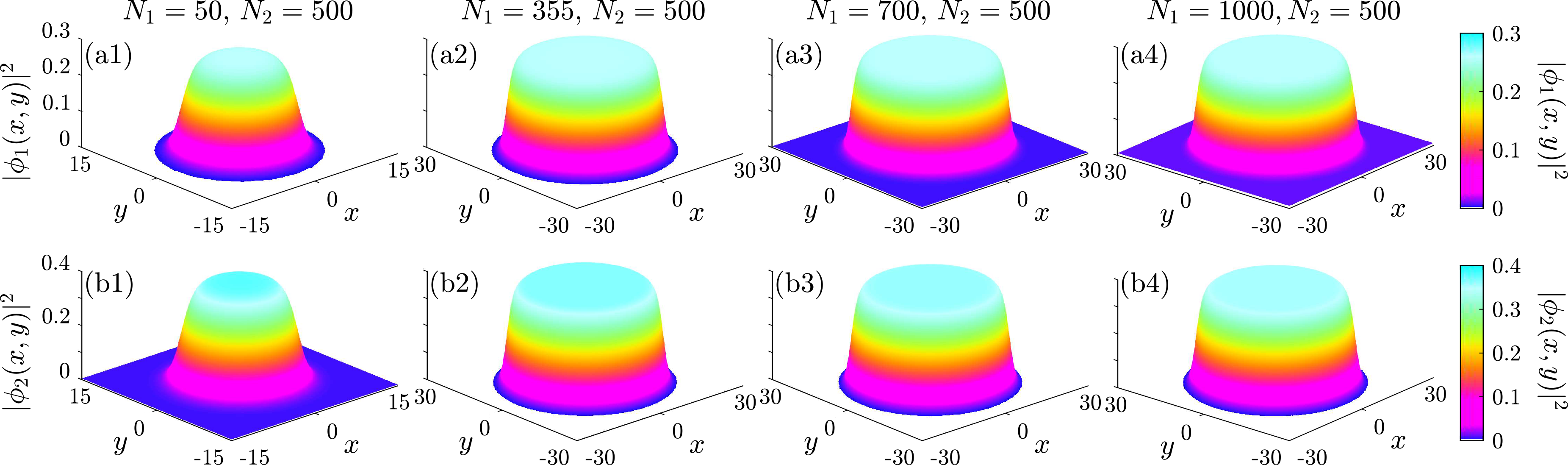}
\caption{Surface densities of computed stationary states of (a1)-(a4) the first $|\phi_{1}(x,y)|^{2}$ and (b1)-(b4) the second $|\phi_{2}(x,y)|^{2}$ components   
for different $N_1$ (see legends) and fixed $N_2=500$ in free space.~In the vicinity of the density-locking condition $|\phi_1|^2/|\phi_2|^2=\alpha =\sqrt{\kappa_1/\kappa_2} \approx 0.707$, the droplet states form in both components 
[panels (a2), (b2)], while deviations from this threshold result in a mixed droplet-gas state in the majority component and a droplet in the minority one, see, e.g. panels (a1), (b1) and (a4), (b4).%
~The self-bound core densities of the two components lock at the ratio $|\phi_1|^2/|\phi_2|^2=\alpha$, and their density amplitudes saturate to the flat-top values 
$|\phi_1|^2 =n^s_1\approx 0.251$ and $|\phi_2|^2 =n^s_2\approx 0.355$, respectively.%
~The remaining excess atoms of the majority component reside in the gaseous tails.%
~In all cases, the intracomponent interaction strengths 
are fixed at $\kappa_1=0.01$ and $\kappa_2=0.02$.}
\label{fig:den_surf}
\end{figure*}

\section{Particle imbalanced two-dimensional droplet phases}\label{sec:GS}

The stationary states discussed hereafter are obtained by setting $\psi_j(x,y,t)= e^{-i \mu_j t} \phi_j(x,y)$, with $\mu_j$ being the chemical potential of the $j$th component, and solving the relevant coupled stationary eGPE system at fixed particle numbers.~To ease the presentation, details of the computational methodology, including the symmetry-informed Newton scheme and its implementation, are discussed in Appendix~\ref{subsec:numerics}.

\subsection{Two-Component Droplet Configurations}\label{subsec:Phases}

\begin{figure*}[ht!]
\centering
\includegraphics[width=1\linewidth]{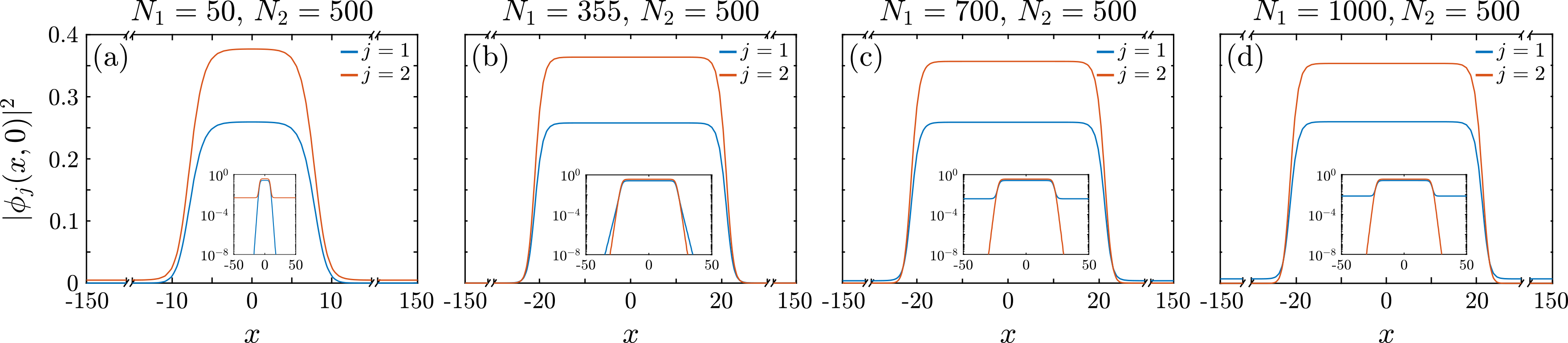}
\caption{(a)-(d) Density profiles of the stationary states of both components, $\abs{\phi_j(x,0)}^2$, in free space for different intercomponent particle imbalances (see legends and the corresponding 2D density distributions in Fig.~\ref{fig:den_surf}).%
~Insets present the densities of the main panels 
on a semi-logarithmic scale to magnify the gaseous fraction.%
~It can be seen that the flat-top droplet cores in both components have reached their saturation values $n_1^s \approx 0.25$ and $n_2^s \approx 0.36$.~As in Fig.~\ref{fig:den_surf}, deviations from the density-locking condition yield mixed droplet-gas states whose gaseous fragment is enhanced for larger particle imbalance.~The remaining system parameters are the same as those in Fig.~\ref{fig:den_surf}.}
\label{fig:den_profs}
\end{figure*}

We investigate the stationary configurations of 2D particle- and interaction-imbalanced two-component droplets in free space, i.e., $\omega=0$, with interaction strengths $\kappa_1=0.01$, $\kappa_2=0.02$ corresponding to $\alpha \approx 0.707$.~We vary the atom number of the first component, i.e., $N_{1}$ while $N_{2}$ is kept fixed at $N_{2}=500$.%
~To visualize the ensuing droplet states, we present 
their
density distributions, $\abs{\phi_j(x,y)}^2$
in Fig.~\ref{fig:den_surf} along with
their profiles along $x$ at fixed $y=0$, i.e.
$\abs{\phi_j(x,0)}^2$ 
in Fig.~\ref{fig:den_profs}. 

Starting with a prominent intercomponent population imbalance, e.g., $N_1=50$, we find that all atoms of the first (minority) component assemble into a spatially localized droplet configuration [Fig.~\ref{fig:den_surf}(a1) and Fig.~\ref{fig:den_profs}(a)].~In stark contrast, the second (majority) component exhibits a rather deformed distribution [Fig.~\ref{fig:den_surf}(b1) and Fig.~\ref{fig:den_profs}(a)].~In particular, it is characterized by a high-density droplet core 
located within the spatial region 
occupied by the first (minority) component due to their mutual binding,
together with 
a significantly more dilute gaseous background 
formed by the remaining (excess) atoms that are not accommodated in the central bound state.%
~The number of atoms of the majority component that participate in the mutually bound droplet core, $N_2^c$, is fixed by the density-locking relation $N_{1}/N_{2}^{c}=\alpha$, yielding $N_{2}^{c}=N_{1}/\alpha$.%
~The coexistence of the aforementioned segments in the majority component becomes particularly apparent in the inset of Fig.~\ref{fig:den_profs}(a),
which presents the profiles on a logarithmic scale; 
see also Sec.~\ref{sec:TOF} for
a dynamical demonstration of the self-bound and gaseous 
character of these two segments.%
~Such composite droplet-gas states have also been reported in 3D particle-imbalanced mixtures~\cite{pelayo2025droplet,Flynn_imbal_2023}. 

Considering a larger atom number in the first component toward the density-locking condition, $N_1/N_2=\alpha$, leads to appreciably wider droplet cores in both components and a suppression of the gaseous fragment in the second component, see Fig.~\ref{fig:den_surf}(a2), (b2) and Fig.~\ref{fig:den_profs}(b).%
~Here, both components acquire pronounced flat-top density distributions with almost identical spatial extents as can be readily deduced from Fig.~\ref{fig:den_profs}(b) and its inset.~Importantly, the values of the flat-top densities are in line with the analytical prediction of their saturation values, i.e., $n_1^s \approx 0.251$ and $n_2^s \approx 0.355$ discussed in Sec.~\ref{sec:EGPE}. 

Naturally, a further increase of $N_1$, thus breaking the density-locking condition and 
exceeding $N_2$, such as $N_1=700$ [Fig.~\ref{fig:den_surf}(a3)] or $N_1=1000$ [Fig.~\ref{fig:den_surf}(a4)], reverses the roles of the two components, with the first (second) one becoming the majority (minority) one.~Consequently, the above-discussed mixed droplet-gas states are now 
formed in the first component [Figs.~\ref{fig:den_surf}(a3), (b3), (a4), (b4) and Fig.~\ref{fig:den_profs}(c), (d)].~Additionally, the width of the droplet segment is rather insensitive to variations in $N_1$, 
whilst the density amplitude of the gas fraction gradually increases [compare the insets of  Figs.~\ref{fig:den_profs}(c) and (d)].~This behavior is  
in contrast to the one observed in  
the $N_1/N_2<\alpha$ scenario shown in Figs.~\ref{fig:den_profs}(a), (b) and their insets.

This means that the number of atoms of the first (majority) component which can bind to the second (minority) one is approximately fixed 
by $N_1^c = N_2 \alpha \simeq 354$.~The remaining 
atoms, i.e., $N_1-N_1^c$, form the gaseous  fraction~\cite{pelayo2025droplet,Flynn_imbal_2023}, which permeates the entire box aside from the droplet core.~The latter can be approximated as a disk of  radius $\sqrt{N_2/ (\pi n_2^s)}$, which remains fixed since $N_2 = 500$.~The density of the gaseous fraction, $n_1^g$, is thus approximated by the number of excess particles divided by the available area, $L^2 - N_2 / n_2^s$, i.e.,
\begin{equation}
    n_1^g = \frac{ N_1 - N_1^c }  { L^2 - N_2 / n_2^s }.
    \label{Eq:Gas_density_1}
\end{equation}
Evidently, $n_1^g$ increases linearly with $N_1$ [see also the discussion below], and its analytical estimate is in very good agreement with the numerical results 
obtained from the eGPE.~The density of the gas fraction 
of the second component in the $N_1/N_2 < \alpha$ scenario [Figs.~\ref{fig:den_surf}(b1)] can be obtained from Eq.~\eqref{Eq:Gas_density_1} 
under the component relabeling $1\leftrightarrow 2$, yielding:
\begin{equation}
    n_2^g = \frac{ N_2 - N_2^c }  { L^2 - N_1 / n_1^s }.
    \label{Eq:Gas_density_2}
\end{equation}

An important observation from the above analysis is that the 
spatial extent of the droplet core in the majority component is determined by the atom number of the minority component 
and, 
more generally by, the strengths of the intra- and intercomponent interactions, as indicated by 
our computations (not shown for brevity).~However, the amplitude of the gas fraction depends strongly on the length scale set by the external confinement.~For instance, 
at fixed intercomponent population imbalance, the gaseous fragment is enhanced for smaller box lengths, see also the discussion in Appendix~\ref{sec:Box} for the impact of the domain size and the employed boundary conditions. 

\subsection{Self-Binding from Chemical Potentials}\label{subsec:chem_pot}

\begin{figure*}[ht!]
\centering
\includegraphics[width=1\linewidth]{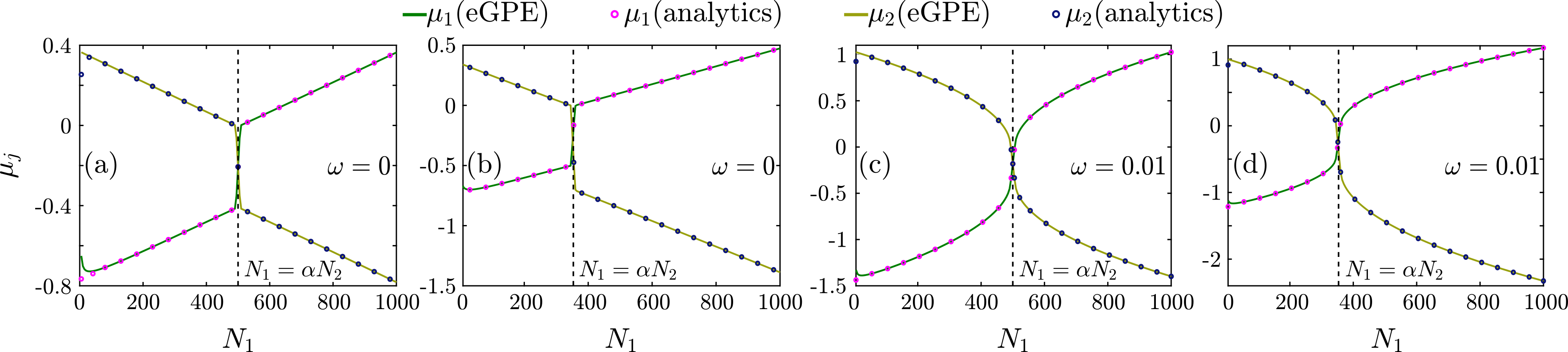}
\caption{Chemical potentials 
$(\mu_{1},\mu_{2})$ of the individual components of the mixture in (a), (b) the absence (i.e., $\omega=0$) and (c), (d) the presence of a radial harmonic trap with $\omega=0.01$ as a function of the atom number $N_1$ 
at fixed $N_2=500$.~The binary setting is characterized by intracomponent interactions (a), (c) $\kappa_1=\kappa_2=0.01$ (namely $\alpha=1$) and (b), (d) $\kappa_1=0.01$, $\kappa_2=0.02$ (i.e., $\alpha \approx 0.707$).~The markers in all panels (see legends) depict the analytical predictions 
for the chemical potentials given by Eqs.~\eqref{Eq:Gas_density_1},~\eqref{Eq:Gas_density_2},~\eqref{eq:Chem_pots_general},~\eqref{eq:Chem_pots_trap}, while the solid lines represent the 2D eGPE numerical results (see legends).~The vertical dotted lines mark the density-locking threshold, $N_1/N_2=\alpha $.~For $N_1/N_2<\alpha$ the chemical potential of the first (minority) component is negative, reflecting its droplet nature, while the second (majority) component has a positive chemical potential due to the presence of the gas fraction.~These roles are reversed for $N_1/N_2>\alpha$ where the first (second) component becomes the majority (minority) one.~Interestingly, the $\mu_j$ dependence appears to be linear (nonlinear) in the absence (presence) of the radial trap. 
}
\label{fig:chemical_pot}
\end{figure*}

To further elucidate the self-bound character of the above-mentioned two-component droplet phases, we subsequently inspect the behavior of their individual chemical potentials, $\mu_j$, with respect to $N_1$ at fixed $N_{2}=500$.%
~Our results are presented in Fig.~\ref{fig:chemical_pot} for both equal $\kappa_1=\kappa_2=0.01$ and unequal $\kappa_1=0.01$, $\kappa_2=0.02$ intracomponent interactions, and in the absence ($\omega=0$) and presence ($\omega=0.01$) of an external harmonic trap. 

Focusing initially on the free space ($\omega=0$) setting [Figs.~\ref{fig:chemical_pot}(a), (b)], it can be 
discerned that the individual chemical potentials feature complementary trends.%
~The latter can be understood from the 
stationary coupled eGPEs
that can be cast as $\mathcal H_j\phi_j=\mu_j\phi_j$, see Appendix~\ref{subsec:numerics}.~Upon neglecting the kinetic contributions therein, multiplying the stationary equation of the second component by $\alpha$, and adding it to that of the first component, the mean-field contributions cancel, thus yielding:
\begin{equation}
    \mu_1+ \alpha \mu_2   =  M \kappa_1 n \ln(n) \left(  1+ \frac{1}{\alpha}  \right).
    \label{eq:Chem_pots_general}
\end{equation}
\par\noindent When both components exhibit a droplet core, the total density remains approximately locked to $n \simeq e^{-1/2}$.~Therefore, any change in $\mu_1$ is reflected by 
an opposite change in $\mu_2$.~Overall, for $N_1 < \alpha N_2$ the chemical potential of the first (minority) component is negative due to its self-bound droplet nature, while $\mu_2$ (majority) is positive as a consequence of the presence of the gaseous fragment [see also Sec.~\ref{subsec:Phases} and Figs.~\ref{fig:den_surf}(a1), (b1)].

Since $\mu_2>0$ is dominated by the contribution of the gaseous fraction, 
a simple analytical estimate can be derived from $\mathcal{H}_2\phi_2=\mu_2\phi_2$ (see Appendix~\ref{subsec:numerics}).%
~Indeed, for radii larger than the droplet core, the two 
components effectively decouple, since $\abs{\phi_1}^2=0$. Moreover, both the kinetic 
contribution and logarithmic nonlinearity can be neglected (to leading order) for the second component, since the gas fraction is nearly spatially uniform and characterized by a very 
low density, $n_2^g$.~Therefore, $\mu_2 \simeq M n_2^g$, thus displaying an approximately linear dependence 
on $N_1$ (at fixed $N_2$), which is in very good agreement with the numerical results 
obtained from the eGPE [Fig.~\ref{fig:chemical_pot}(a), (b)].~By virtue of Eq.~\eqref{eq:Chem_pots_general}, the chemical potential of the first component can also be adequately estimated.

In the vicinity of $N_1/N_2=\alpha$,
highlighted by the vertical
dotted lines in Fig.~\ref{fig:chemical_pot}(a), (b), the chemical potentials 
exhibit an abrupt change in slope.~Specifically, unequal intracomponent
interactions shift 
the density-locking threshold to smaller $N_1$, break the symmetry between the individual chemical potentials, and lead to  
different rates of variation 
of $\mu_j$ as a function of $N_1$ [compare Figs.~\ref{fig:chemical_pot}(a) and (b)].%
~Beyond this threshold, the two components interchange roles, leading to a positive (negative) $\mu_1$ ($\mu_2$).~This behavior 
signals the emergence of a gaseous fragment in the first component, 
which now 
becomes the majority component.%
~In a similar vein, the chemical potential of the majority component can be approximated by 
that associated with 
its gaseous fragment, i.e., $\mu_1 \simeq M n_1^g$.~Furthermore, $\mu_2$ can be readily estimated from Eq.~\eqref{eq:Chem_pots_general}, with both approximations being in very good agreement with the eGPE results [Fig.~\ref{fig:chemical_pot}(a), (b)].
Notice that the chemical potentials can be tuned by varying the box length, which affects the density of the  gaseous fractions, and hence $\mu_1$ and $\mu_2$, see also Eqs.~\eqref{Eq:Gas_density_1},~\eqref{Eq:Gas_density_2} and the discussion in Appendix~\ref{sec:Box}. 

On the other hand, upon considering a weak harmonic trap with frequency $\omega=0.01$, we observe that the above-described complementary behavior of the individual chemical potentials persists [Figs.~\ref{fig:chemical_pot}(c), (d)].~Inside the droplet cores the effect of the weak  harmonic potential can be neglected, and therefore the chemical potentials still approximately satisfy Eq.~\eqref{eq:Chem_pots_general}.~However, in contrast to their untrapped counterparts, both chemical potentials 
exhibit a nonlinear dependence on $N_1$, with this behavior becoming especially prominent toward the density-locking threshold. 

Away from the droplet cores, the gaseous fractions 
can be approximated by a Thomas-Fermi profile~\cite{pelayo2025droplet}, i.e. $n_j^g = (\mu_j - V) / M$, where $j=1,2$.~Integration of the density profiles up to the Thomas-Fermi radius yields the number of excess atoms, $N_j -N_j^c$.~Since the chemical potential is proportional to the square of the Thomas-Fermi radius~\cite{Dalfovo_BEC}, the chemical potentials 
associated with the gaseous fractions of the majority components can be approximated by
\begin{equation}
\label{eq:Chem_pots_trap}
    \mu_j \simeq \omega \sqrt{\frac{M ( N_j-N_j^c )}{\pi}}, \quad j=1,2.
\end{equation}
This estimate is in very good agreement with the numerical results, see Fig.~\ref{fig:chemical_pot}(c), (d).~The chemical potential of the minority component features a complementary square-root behavior as dictated by 
Eq.~\eqref{eq:Chem_pots_general}.

Beyond the density-locking threshold, i.e. $N_1>\alpha N_2$, the two components interchange character.~Explicitly, the chemical potential $\mu_1$ of the majority  component, accommodating the gaseous fragment, increases toward larger positive values, whilst that of the minority component ($\mu_2$) becomes more negative. 

\subsection{Droplet Stability}\label{subsec:stability}

To assess the spectral stability of the above-discussed two-component 2D droplet configurations and shed light  
on their collective excitations, we perform a BdG linearization analysis of the coupled set of eGPEs [Eqs.~(\ref{eq:egpe_dimless})].~In doing so,
we introduce small-amplitude perturbations around the stationary states identified in Sec.~\ref{subsec:Phases} via the ansatz:
\begin{equation}
\psi_j=e^{-i\mu_jt}\Big\{\phi_j+\varepsilon\Big[u_j(x,y)\,e^{\lambda t}+v_j^*(x,y)\,e^{\lambda^*t}\Big]\Big\},
\label{eq:Bdg_ansatz}
\end{equation} 
where $j=1,2$, and $\varepsilon \ll 1$ represents the small perturbation amplitude.~The spatial profiles of the perturbation, i.e., the eigenfunctions are given by $(u_j, v_j)$, whereas $\lambda \coloneqq -i\Omega$ defines the relation between the BdG eigenvalue $\lambda$ and the associated excitation (eigen)frequency $\Omega$.%
~Substituting this ansatz into Eqs.~(\ref{eq:egpe_dimless}) and retaining terms up to first order in $\varepsilon$, we arrive at the ensuing BdG eigenvalue problem, which 
is presented in Appendix~\ref{sec:BdG}.

\begin{figure*} [ht!]
\centering
\includegraphics[width=1\linewidth]{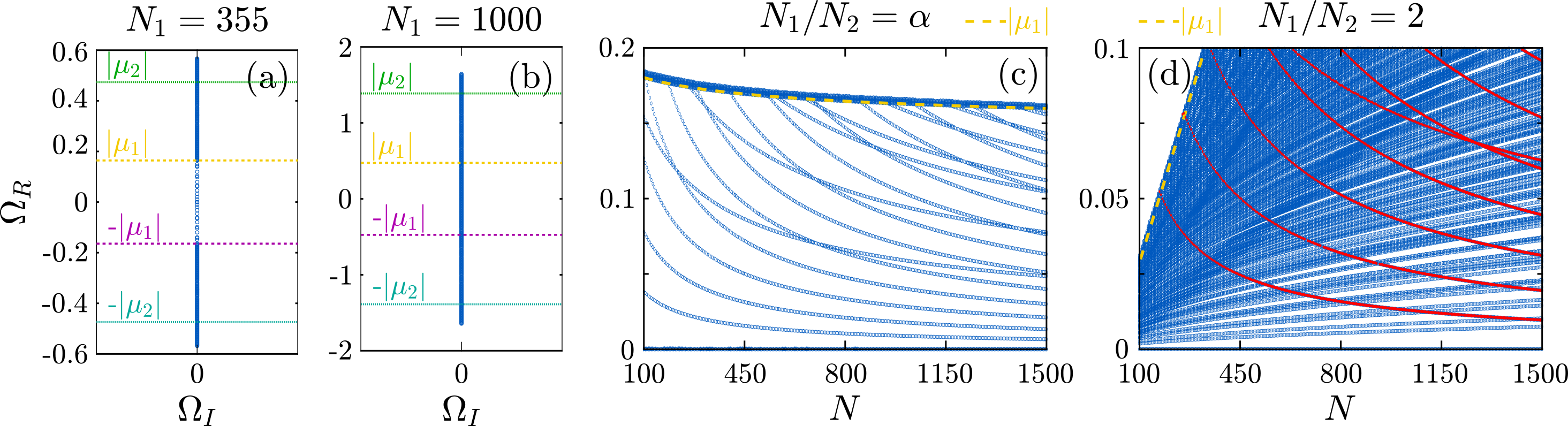}
\caption{(a), (b) Stability spectra 
in the complex-frequency plane spanned by $\Omega_{R}$ and $\Omega_{I}$ for different particle imbalances ($N_1=355$, $N_2=500$) and ($N_1=1000$, $N_2=500$) depicted in Fig.~\ref{fig:den_profs}(b) and (d).~Dashed (dotted) lines mark the respective chemical potentials $\pm \abs{\mu_1}$ ($\pm \abs{\mu_2}$).~Spectral stability takes place with the two-component droplet [panel (a)] exhibiting discrete spectrum for $\abs{\Omega_R} \leq \abs{\mu_1}$, while the droplet-gas [panel (b)] 
displays a quasi-continuous spectrum 
throughout.%
~(c) [(d)] BdG excitation spectrum of the two-component droplet [droplet-gas] states with respect to $N=N_1+N_2$ at fixed $N_1/N_2=\alpha=0.707$ [$N_1/N_2 =2$].~In the two-component droplet state of panel (c), distinct excitation branches cross the particle emission threshold, $\abs{\mu_1}$, for decreasing $N$. Notably, in the droplet-gas state of panel (d), the 
distinct collective excitation droplet branches (red lines in panel (d)) are embedded in the quasi-continuum (blue markers in panel (d)) created by the gas fraction.}
\label{fig:stab}
\end{figure*}

We solve the BdG problem numerically using the SLEPc eigenvalue solver, which is interfaced with our FreeFEM++ code~\cite{SADAKA2025109378}.%
~We note that the stationary states are deemed spectrally stable if all 
eigenfrequencies $\Omega$ are real; the presence of eigenfrequencies with a non-vanishing positive imaginary part signals an instability.~Indeed, if the unstable eigenfrequency is purely imaginary, it corresponds to an exponentially unstable mode; in contrast, if the instability is characterized by a genuine complex eigenfrequency, the instability is oscillatory.~As a consistency check of our BdG computations, we verified the presence of 8 eigenvalues lying very close to the origin, organized into 4 pairs and associated with the 4 neutral directions of the system in free space (see Appendix~\ref{subsec:numerics} for details on the underlying symmetries and their generators).~These correspond to 2 independent phase symmetries and 2 global translation symmetries in the $x$- and $y$-directions.~The largest magnitude among these near-zero eigenvalues is $\mathcal{O}(10^{-5})$ using $P^2$ elements and decreases to $\mathcal{O}(10^{-8})$ using $P^{3}$ elements.~Note that in the presence of a radial trap, the translational symmetries are broken and the only neutral modes in the spectrum are those associated with the 2 independent phase symmetries.

Representative BdG excitation spectra 
in the complex-frequency plane 
spanned by $\Omega_{R}$ and $\Omega_{I}$ are presented in Fig.~\ref{fig:stab}(a), (b) for two distinct intercomponent population imbalances 
at fixed interactions.~In particular, we 
consider (i) a configuration 
close to the density-locking condition, where both components 
host self-bound droplets [Fig.~\ref{fig:den_profs}(b)], and (ii) a state that appreciably deviates from this condition, where a gaseous 
fraction develops around the droplet core of the majority component [Fig.~\ref{fig:den_profs}(d)].%
~For both cases, the 
spectra are initially computed 
using 5,000 eigenfrequencies of smallest magnitude.~We 
subsequently extend the sampled spectral range through additional shift-invert 
computations centered at different spectral shifts, obtaining approximately
13,000 eigenfrequencies 
in Fig.~\ref{fig:stab}(a), and 
30,000 in Fig.~\ref{fig:stab}(b).
~This extension allows us to probe for potentially unstable modes over 
a broader spectral range, extending 
beyond the first particle-emission threshold.~We report that no such modes are found within the resulting spectral window, since all additional eigenfrequencies exhibit vanishing imaginary parts, further 
corroborating the spectral stability of the underlying stationary configurations.%

~The distribution of the eigenfrequencies along the real axis 
characterizes the 
collective excitations supported by the two-component 2D droplet configurations.%
~Importantly, 
the spectrum depends 
strongly on the nature of the two-component droplet phase.
~At $N_1/N_2 = \alpha$, where self-bound droplets 
form in both components [Fig.~\ref{fig:den_profs}(b)], the spectrum is discrete below the particle emission threshold, $\pm \abs{\mu_1}$, of the first (minority) component [Fig.~\ref{fig:stab}(a)].~This behavior is 
consistent with that previously reported for 
effective single component droplets~\cite{tylutki2020collective,Charalampidis_2comp_drops}.%
~In sharp contrast, away 
from the density-locking condition, where a droplet-gas configuration 
emerges [Fig.~\ref{fig:den_profs}(d)], 
the spectrum 
acquires a quasi-continuous character 
[Fig.~\ref{fig:stab}(b)].%
~This behavior originates from the presence of the gaseous fraction.

Of particular interest is the location of the excitation branches relative to 
the individual chemical potential scales, i.e., $\pm|\mu_{j}|$.~
For a self-bound droplet, collective excitation frequencies exceeding the corresponding particle-emission threshold, $\abs{\mu_j}$, are energetically allowed to couple to the continuum of unbound states, 
as illustrated for the self-bound components in Fig.~\ref{fig:stab}(a) and (b).~This opens channels for particle emission and 
points to possible droplet self-evaporation processes~\cite{Ferioli_evaporation,fort2021self}.~This behavior can be readily seen in the BdG spectra depicted in Figs.~\ref{fig:stab}(c) and (d) for the two-droplet and droplet-gas configurations, respectively.
~Indeed, distinct collective excitation branches cross the particle-emission threshold 
$|\mu_{1}|$ as $N$ decreases for the two-droplet configuration, evidencing their coupling 
to the continuum of scattering states.~In the droplet-gas case of Fig.~\ref{fig:stab}(d), the gaseous component instead generates a quasi-continuum in which distinct droplet-like collective excitation branches remain discernible.

Notice the discrete nature of the excitation spectrum below the particle-emission threshold in the two-droplet states [Fig.~\ref{fig:stab}(c)], in contrast to the quasi-continuum emerging in the droplet-gas configurations [Fig.~\ref{fig:stab}(d)] due to the presence of the gaseous fraction\footnote{We remark that in the BdG spectra presented in Fig.~\ref{fig:stab}(c), (d), only eigenvalues slightly above $\abs{\mu_1}$ are shown for better visualization, whereas those extended to $\abs{\mu_2}$ are omitted.}.
Interestingly, distinct droplet-like collective excitation branches remain discernible within this quasi-continuum [red lines in Fig.~\ref{fig:stab}(d)].~Their excitation frequencies decrease with increasing $N$, thus resembling the behavior of their counterparts in the two-droplet states [Fig.~\ref{fig:stab}(c)].~This suggests that the droplet cores retain their characteristic collective excitation structure despite the presence of the surrounding gas, thereby 
revealing the composite nature of these configurations also at the level of 
the excitation spectrum.%
~Interestingly, owing to the distinct chemical potentials of the two components, an excitation may lie above the particle-emission threshold of 
the self-bound component while remaining 
embedded in the excitation continuum associated with the gaseous component
[Fig.~\ref{fig:chemical_pot}(a), (b)].

Furthermore, the embedding of the droplet-like 
distinct collective excitation branches within the quasi-continuum 
associated with the gaseous fraction [Fig.~\ref{fig:stab}
(d)] suggests the possibility of energy transfer from the droplet cores to the surrounding gas through coupling to 
the unbound  excitations of the latter.%
~Strikingly, this property may provide an additional relaxation channel 
even for droplet collective excitations lying below the particle-emission threshold of the self-bound component, a mechanism that is absent 
in isolated quantum droplets and 
warrants further investigation.

\begin{figure*}[ht!]
\centering
\includegraphics[width=0.93\linewidth]{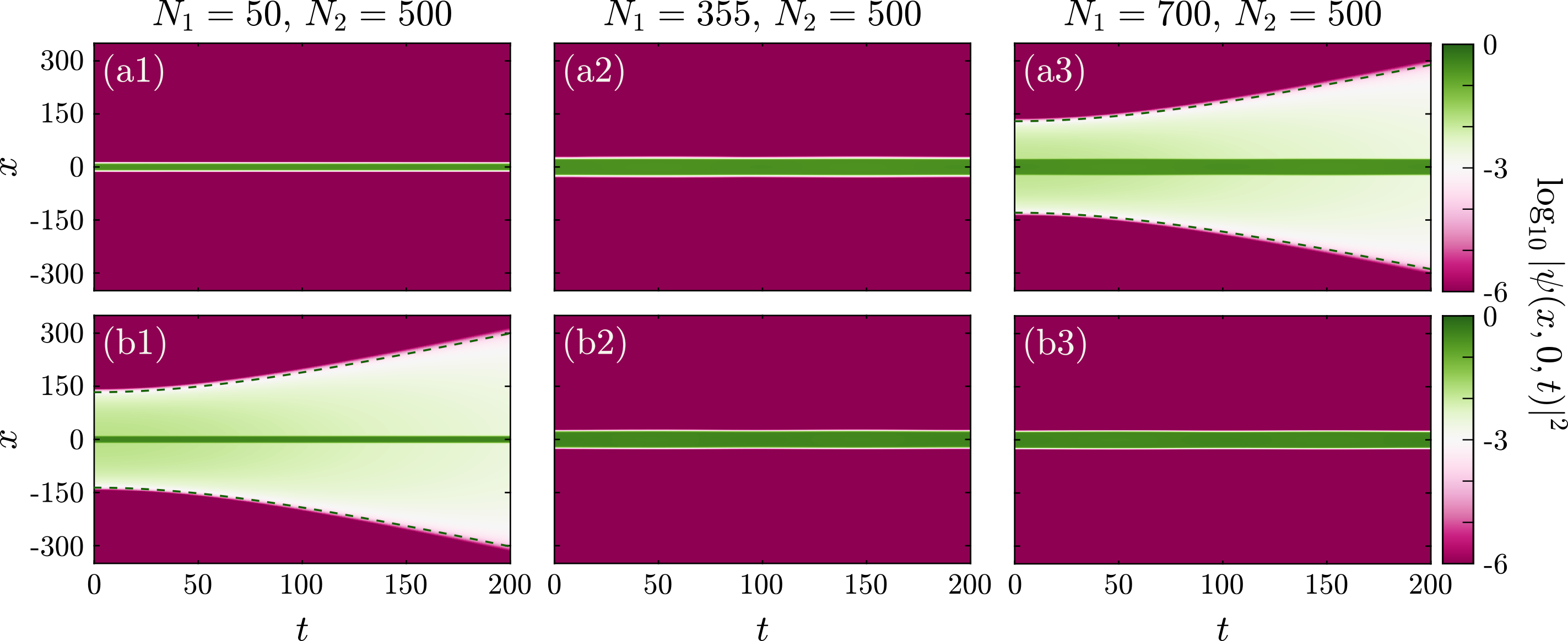}
\caption{Simulated TOF 
dynamics, 
showing the logarithmic density, i.e., $\log_{10}|\psi_{j}(x,0,t)|^{2}$ for the (a1)-(a3) first ($j=1$) and (b1)-(b3) second ($j=2$)  components after switching off the external radial harmonic trap with $\omega=0.01$ at $t=0$, for different intercomponent population imbalances (see legends).%
~At the density-ratio locking condition $N_1/N_2=\alpha$ both components form droplets, which are essentially unaffected by the trap release [panels (a2), (b2)].~Otherwise, when $N_1/N_2 \neq \alpha$, mixed droplet-gas configurations emerge [e.g., panels (b1), (a3)], and it becomes apparent that the droplet segment remains intact, while the gaseous fragment expands.~The dashed lines represent the analytical estimate of the gas expansion rate given by Eq.~(\ref{eq:expansion_rate}) with $\gamma_c = 0.0436$ [panel (b1)] and $\gamma_c = 0.0209$ [panel (a3)], exhibiting good agreement with the full 2D coupled eGPEs results.~The remaining system parameters are the same as those in Fig.~\ref{fig:den_surf}.
}
\label{fig:TOF}
\end{figure*}

\section{Expansion Dynamics}\label{sec:TOF} 

To further elucidate the coexistence of the localized droplet core and the gaseous fraction of the two-component mixed droplet configurations that we have discussed so far, we next study their time-of-flight (TOF) expansion dynamics for different intercomponent particle imbalances.%
~Specifically, we introduce a weak external harmonic trap with frequency $\omega=0.01$
in the stationary eGPE system, and identify the corresponding droplet configurations using Newton's method.~The converged states are practically similar to the free-space ground states [Fig.~\ref{fig:den_profs}] but feature slightly lower peak amplitudes.~Moreover, the gaseous tails are less extended and vanish at the trap edges, see also Refs.~\cite{Charalampidis_2comp_drops,pelayo2025droplet} for similar structures in one- and three-dimensional settings.~We use the converged trapped configuration as the initial condition for the time-dependent eGPE system in free space [cf. Eqs.~\eqref{eq:egpe_dimless_1}]; that is, the external potential is switched off, and we monitor the spatio-temporal evolution of the state.%
~This protocol is routinely employed in ultracold gas experiments for imaging the evolution of atomic densities~\cite{Bloch_many,wolswijk2025trapping},  
and in particular for probing the bound-state nature of quantum droplets~\cite{cabrera2018quantum,Cavicchioli,zhang2026two}.

The underlying spatio-temporal evolution of the logarithmic densities of each component, i.e. $\log_{10}\abs{\psi_j(x,0,t)}^2$ with $j=1,2$, for fixed $N_2=500$ and varying $N_1$, and hence for distinct intercomponent population imbalances, is presented in Fig.~\ref{fig:TOF} to assess the resilience of the states.%
~For simplicity, in the following discussion, the interaction strengths $\kappa_1$ and $\kappa_2$, and the density locking ratio $\alpha$ are kept fixed, although we have checked that the same dynamical response 
occurs for the corresponding phases
associated with the other ($\kappa_1$, $\kappa_2$, $\alpha$) combinations considered in Sec.~\ref{sec:GS}. 

In the case of $N_1=50$, the 
$j=1$ (minority) component remains spatially localized throughout the evolution [Fig.~\ref{fig:TOF}(a1)] as can be inferred 
from its nearly unaltered density structure, thereby manifesting its self-bound character.~A similar behavior occurs for the central droplet fragment of the majority 
(i.e., $j=2$) component [Fig.~\ref{fig:TOF}(b1)], which is bound to the minority one.~In sharp contrast, the excess atoms of the majority component residing
in the density tails undergo a pronounced outward expansion after the trap release.~This complementary response demonstrates the composite nature of the initial  configuration, 
in which a self-bound droplet is surrounded by a dilute gas of excess atoms.%
~The latter, being unconfined after removing the trap, 
spreads over increasingly larger spatial regions in the course of the temporal evolution of the system.~Naturally, the expansion of the gaseous fragment is accompanied by a gradual reduction in its density amplitude, see Fig.~\ref{fig:TOF}(b1).

To further verify the gaseous character of the expanding density fragment 
of the $j=2$ (majority) component, it is instructive to obtain a semi-analytical estimate of its expansion edges.~This can be achieved through the following assumptions: 
(i) the density of the minority component is vanishingly small sufficiently far away from the droplet core [Fig.~\ref{fig:TOF}(a1)], implying that the two components effectively decouple in this region, and (ii) the gaseous fraction of the majority component expands independently of the droplet core of that component [Fig.~\ref{fig:TOF}(b1)].~Accordingly,
the dynamics of the gaseous fragment can be approximately described by an effective single-component eGPE encompassing both the repulsive cubic and the logarithmic nonlinearities:
%
\begin{align}
i\frac{\partial\psi^g_j}{\partial t}=
\left[-\frac{1}{2}\nabla^2+V+M|\psi^g_j|^2\left(1+\kappa_{j}\ln|\psi^g_j|^2\right)\right]\psi_{j}^{g}
\label{eq:reduced_single_comp}
\end{align}
%

We employ the hydrodynamic formulation of 
Eq.~\eqref{eq:reduced_single_comp}, see Appendix~\ref{sec:hydro} for details and 
Ref.~\cite{bristy2026radial} for a related hydrodynamic treatment of the 2D eGPE.~Furthermore, the quantum pressure is neglected, and we rescale the gas density according to $n^g_j(r,t)=b^{-2}(t)n_j^g(r/b(t),0)$, where $r=\sqrt{x^2+y^2}$, and the scaling  prefactor $b^{-2}(t)$ ensures the conservation of particle number.
~Such a rescaling reflects the 
dilation that a quantum gas undergoes upon variations of the trapping frequency~\cite{kagan1996evolution,Castin_Bose_1996}.%
~The associated radial superfluid velocity is given by $\mathbf{v}_r(r,t)=r\dot{b}(t)/b(t)$~\cite{Castin_Bose_1996}, while the instantaneous radius of the expanding gas cloud follows $R(t)=R(0)b(t)$.~The scaling parameter, $b(t)$, satisfies:
\begin{equation}
\ddot{b}(t)=\frac{\omega^2}{b^3(t)}\left[1-\gamma_c\ln b(t)\right],\label{eq:expansion_rate}
\end{equation}
with initial conditions $b(0)=1$ and $\dot{b}(0)=0$, and $\dot{()}$ stands for differentiation with respect to time.~The parameter 
$\gamma_c = 2M\kappa_j I_2 / (\omega^2 R_2)$
quantifies the contribution of the logarithmic nonlinearity to the expansion dynamics and depends on the initial density distribution of the gaseous fragment and the interaction strength $\kappa_j$.~Indeed, the integrals $I_2=\int d{\bf r}~ [n_j^g(r,0)]^2$, and $R_2 = \int d\mathbf{r}~ \mathbf{r}^2 n_j^g(r,0)$ are evaluated numerically using the initial density distribution of the gaseous fragment.

\begin{figure*}[ht!]
\centering
\includegraphics[width=0.97\linewidth]{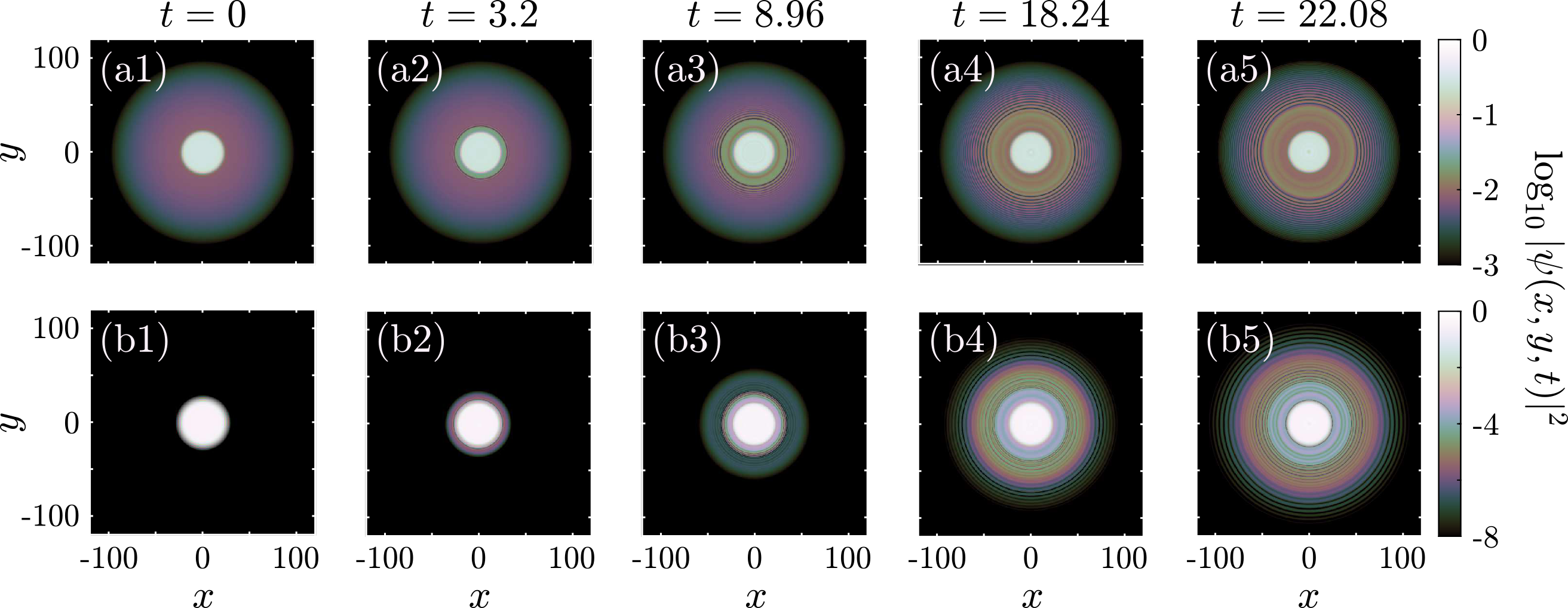}
\caption{Snapshots of the 2D logarithmic density distributions, i.e., $\log_{10}(\abs{\psi_j(x,y,t)}^2)$, of the (a1)-(a5) first (majority, $N_1=1000$) and (b1)-(b5) second (minority, $N_2=500$) component at selected times 
(see legends) following an interaction quench at $t=0$ from ($\kappa_1=0.01$, $\kappa_2=0.02$) to ($\kappa_1=0.01$, $\kappa_2=0.025$).~Concentric oscillatory density structures nucleating in the vicinity of the droplet-gas interface propagate inward through the respective droplet cores, eventually interfering at the center and producing radial focusing that alternates between a density peak [panels (a4), (b4)] and a depression [panels (a5), (b5)].~Simultaneously, outward propagating oscillatory density patterns exhibiting shock-like characteristics develop within the gaseous tails of the first component, see panels (a3)-(a5) and Figs.~\ref{fig:1D_density_profs_dyn}(c)-(e). 
The two-component system features a weak radial trap with $\omega=0.01$.}
\label{fig:2D_density_dyn}
\end{figure*}

We would like to point out that in the limit of $\gamma_c=0$, Eq.~(\ref{eq:expansion_rate}) admits the known analytical solution $b(t)=\sqrt{1+\omega^2 t^2}$ describing the expansion of a harmonically confined 2D Bose gas within the Thomas-Fermi approximation~\cite{Dalfovo_BEC,muga2009frictionless,kagan1996evolution,Rath_equilibrium_2010}.~Such an approximation has also been successfully used to capture the expansion boundaries of the gaseous fraction in 3D droplet-gas states~\cite{pelayo2025droplet}.~

In contrast, Eq.~(\ref{eq:expansion_rate}), by incorporating the nonlinear logarithmic density dependence associated with the beyond mean-field contribution, introduces a correction to this conventional scaling behavior~\cite{Lima_quantum_2011} and indeed 
more accurately captures the expansion of the gaseous fragment.~We remark that Eq.~(\ref{eq:expansion_rate}) predicts a reduced expansion 
rate for $\gamma_c>0$ as the gas becomes more dilute, in contrast to the conventional analytical solution for $b(t)$ within the Thomas-Fermi approximation.%
~For instance, in the case of $\gamma_c = 0.05$ [$\gamma_c = 0.5$] relative deviations of the order of $0.3~\%$ [$3~\%$] from the $\gamma_c = 0$ prediction occur at evolution times $t=200$.%
~The resulting semi-analytical prediction for the expansion boundaries is depicted by the dashed lines in Fig.~\ref{fig:TOF}(b1), exhibiting excellent agreement with the expansion dynamics obtained from the full 2D coupled eGPEs [Eqs.~\eqref{eq:egpe_dimless}].~This agreement additionally corroborates the gaseous character of the excess atoms, indicating that their expansion dynamics can be understood, to a good approximation, independently of the self-bound droplet core accommodated in the same component. 

Upon increasing the atom number of the $j=1$ component from $N_{1}=50$ 
to 
$N_1=355$, thereby satisfying the density-ratio locking condition $N_1/N_2=\alpha$, we observe that both components retain their shape after releasing the external confinement [Figs.~\ref{fig:TOF}(a2), (b2)].~This behavior is in line with the character of the respective stationary configurations [Fig.~\ref{fig:den_profs}(b)], where practically all atoms of each component reside in their respective self-bound droplets.%
~Also, as expected, the spatial extent of the self-bound states is larger than that of the $N_1=50$ configuration; indeed, compare Fig.~\ref{fig:TOF}(a1) with Fig.~\ref{fig:TOF}(a2), since in the latter case a larger number of atoms is accommodated within the droplet. 

Finally, upon further increasing the particle number of the $j=1$ component, i.e., from $N_{1}=355$ to $N_{1}=700$ (again, at fixed $N_{2}=500$), thus moving beyond the density-locking condition, we observe a reversal of the expansion dynamics of the two components compared with the $N_1=50$ scenario.~Here, the $j=1$ component becomes the majority, featuring a robust droplet core and an expanding gas fragment [Fig.~\ref{fig:TOF}(a3)], while the $j=2$ (now minority) component remains unaffected by the trap release throughout the evolution [Fig.~\ref{fig:TOF}(b3)].~Again, the expansion rate of the majority component is adequately described by the hydrodynamic prediction of Eq.~\eqref{eq:expansion_rate} using the interaction strength $\kappa_1$, see the dashed lines in Fig.~\ref{fig:TOF}(a3).~Note also that the spatial extent of the droplet cores [Figs.~\ref{fig:TOF}(a3), (b3)] is almost the same as in the 
density-locked setup
[Figs.~\ref{fig:TOF}(a2), (b2)].~This is consistent with the ground-state analysis (Sec.~\ref{subsec:Phases}), where the excess atoms of the first component populate its gaseous fragment, since the droplet core population is constrained by the density-locking condition and the atom number of the second component.%
~In summary, the distinct expansion dynamics of the droplet and gaseous fragments provides a direct experimental signature of their coexistence in particle- and interaction-imbalanced two-component mixtures.

\section{Interaction Quench Dynamics}\label{sec:int_quench}

Having established the coexistence of self-bound droplet cores and gaseous fragments in particle-imbalanced mixtures, we next briefly explore the intracomponent interaction quench dynamics of these composite configurations.~This study aims to unveil the spontaneous nucleation of nonlinear density excitations emerging at the droplet-gas interface, with the objective to inspire more elaborate future studies on the controlled generation of patterns and extreme hydrodynamic excitations in droplets.

\begin{figure*}[t!]
\centering
\includegraphics[width=0.97\linewidth]{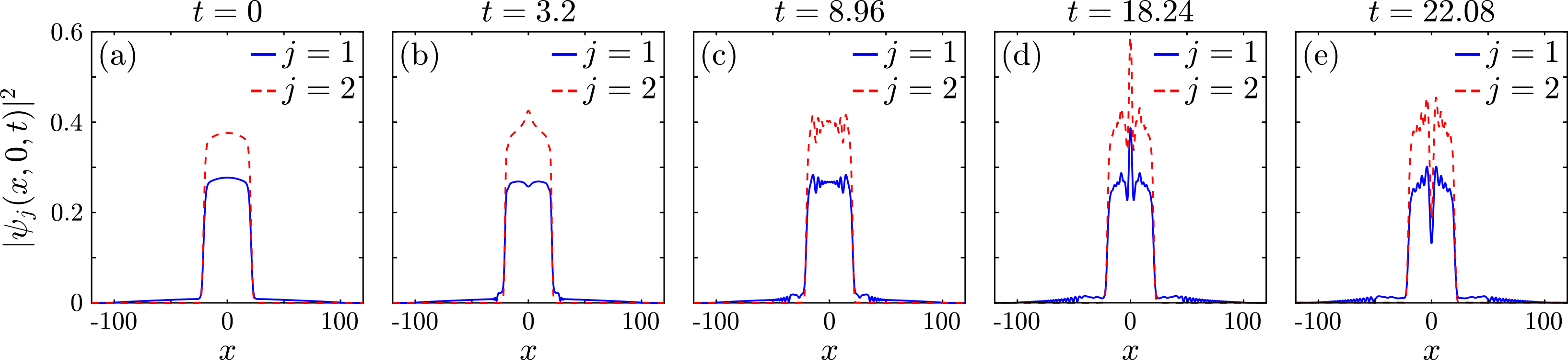}
\caption{Density profiles $\abs{\psi_j(x,0,t)}^2$ 
at the same times as those in Fig.~\ref{fig:2D_density_dyn} 
after an interaction quench from ($\kappa_1=0.01$, $\kappa_2=0.02$) to ($\kappa_1=0.01$, $\kappa_2=0.025$).~Counterpropagating density undulations, reminiscent of wave breaking emanate from the droplet edges [panels (b), (c)] and propagate toward the droplet center [panel (d)], where they interfere, yielding a localized structure that oscillates between a peak [panel (d)] and a dip [panel (e)].
~Outward propagating oscillatory structures within the gaseous fraction of the first (majority) component are also discernible.~Other system parameters are the same as those in Fig.~\ref{fig:2D_density_dyn}.}
\label{fig:1D_density_profs_dyn}
\end{figure*}

~As a representative example, we consider the stationary state of the binary system characterized by the initial intracomponent interactions ($\kappa_1=0.01$, $\kappa_2=0.02$), and abruptly change the interaction of the second component to $\kappa_2=0.025$ at $t=0$ while keeping $\kappa_1$ fixed.~Such a protocol can be realized using the Feshbach resonance of $^{39}$K~\cite{cheiney2018bright,semeghini2018self} from a magnetic field $B=56.5$G to $B=56.87$G.~It essentially alters the density-locking condition of the two-component droplet from $\alpha \approx 0.707$ to $\alpha \approx 0.632$, thereby triggering a rearrangement of the local droplet densities of both components. 

Interestingly, the flat-top density profiles of the droplet cores (being locally homogeneous) along with their sharp surfaces, offer the possibility of realizing a matter-wave analogue of Riemann-type initial conditions [Fig.~\ref{fig:2D_density_dyn}(a1), (b1) and Fig.~\ref{fig:1D_density_profs_dyn}(a)].~Notice here that conventional Riemann initial conditions were shown to facilitate the generation of dispersive shock waves in 1D droplet backgrounds~\cite{Chandramouli_shocks}.~Accordingly, the interaction quench perturbs the equilibrium droplet-gas interface, triggering the dynamical formation of radial nonlinear wavefronts in its vicinity.

~To monitor the ensuing dynamics, we showcase representative 2D density distributions, $\abs{\psi_j(x,y,t)}^2$, in Fig.~\ref{fig:2D_density_dyn}, together with their corresponding profiles along the $x$-direction, $\abs{\psi_j(x,0,t)}^2$, in Fig.~\ref{fig:1D_density_profs_dyn}.~At the initial stages of the evolution, density modulations emerge in the vicinity of the droplet surface, as can be inferred from Figs.~\ref{fig:2D_density_dyn}(a2), (b2) and Fig.~\ref{fig:1D_density_profs_dyn}(b),  becoming progressively more pronounced and resembling nonlinear wave breaking~\cite{el2016dispersive}.~Specifically, the associated circular wavefronts, reflecting the radial symmetry of the underlying initial droplet configuration, propagate inward and gradually develop into concentric oscillatory density structures across both droplet cores, see, e.g., Figs.~\ref{fig:2D_density_dyn}(a3), (b3) and Fig.~\ref{fig:1D_density_profs_dyn}(c).~We remark that although the interaction quench is performed solely in $\kappa_2$, appreciable radial wavefronts also appear in the first component, manifesting the effect of the intercomponent coupling.

Another interesting feature of the emergent dynamics is the formation of outward propagating oscillatory density patterns across the gaseous fragment of the first (majority) component [Figs.~\ref{fig:2D_density_dyn}(a3)-(a5)].~The oscillatory behavior of these wavefronts is reminiscent of radially-symmetric dispersive shock waves~\cite{Hoefer_DSW}, whose characterization is an intriguing direction for future research.~The above phenomenology suggests that nonlinear density excitations originate at the droplet-gas interface and propagate both towards the droplet center and outwards into the surrounding gas.~This highlights the non-trivial role of the gaseous fragment in the observed dispersive hydrodynamic response of the composite droplet configuration.

At later evolution times, the aforementioned inward counterpropagating wavefronts arrive at the droplet center, where they interfere, producing a radial focusing event that is imprinted as a density merger of appreciable amplitude [Fig.~\ref{fig:2D_density_dyn}(a4), (b4) and Fig.~\ref{fig:1D_density_profs_dyn}(d)].~Subsequently, this central density structure oscillates between a peak and a depression during the dynamics [Fig.~\ref{fig:2D_density_dyn}(a4), (b4), (a5), (b5) and Fig.~\ref{fig:1D_density_profs_dyn}(d), (e)].~Interestingly, despite the nucleation and interaction of these nonlinear excitations, both droplet cores largely retain their spatial extent and overall circular symmetry throughout the evolution.~This is indicative of the resilience of the self-bound structures against interaction perturbations.~Clearly, these findings pave the way for further explorations of dispersive hydrodynamics in self-bound quantum matter, while the binary nature of the system further enriches the possible types of excitations that can develop.

\section{Summary and perspectives}\label{sec:conclusions}

We have explored the existence, spectral stability and non-equilibrium dynamics of particle- and interaction-imbalanced two-component quantum droplets in 2D, within the coupled eGPE framework and for
experimentally accessible system parameters.~We report that in the vicinity of the density-locking condition, both components form self-bound droplet states with nearly identical spatial extents 
but distinct flat-top densities, in excellent agreement with their analytically predicted saturation values.~Interestingly, we find that away from this threshold composite droplet-gas configurations emerge.~These consist of a droplet in the minority component and a droplet core in the majority one, accommodating an interaction-dependent number of atoms due to their binding with the minority atoms.~The remaining excess atoms of the majority component reside in a dilute gaseous background surrounding the mutually bound droplet cores.~Importantly, for fixed interactions and confinement length, we find that the spatial extent of the droplet cores is primarily determined 
by the atom number of the minority component, whereas the density of the gaseous fragment can be 
tuned through the intercomponent population imbalance and the spatial extent of the external confinement.~In particular, reducing the latter enhances the amplitude of the gaseous density, thus offering a viable route for its experimental detection. 

Our numerical computations are corroborated by corresponding analytical considerations derived from the full 2D eGPEs, with excellent agreement between the two approaches.~Specifically, we elucidate key equilibrium properties of the aforementioned mixed droplet-gas configurations, including the droplet saturation densities, the number of excess atoms, and the behavior of the individual chemical potentials upon variations of the atom number.%
~The sign of each component's chemical potential reflects its self-bound (negative) and droplet-gas (positive) character.~The chemical potentials exhibit complementary trends upon varying the atom number, featuring a linear (nonlinear) dependence in the absence (presence) of a weak external harmonic trap.~This behavior is traced back to the impact of the confinement on the spatial distribution of the gaseous fragment.%
~Moreover, our BdG analysis corroborates the spectral stability of both the two-component droplet and droplet-gas configurations. 
In the former case, the excitation spectrum is discrete below the particle-emission threshold, which is crossed by different collective excitation branches for decreasing atom number, making self-evaporation energetically accessible.
~In contrast, the droplet-gas configurations feature a quasi-continuum (traced back to the gaseous fraction) and 
distinct droplet-like collective excitation branches.%
~This spectral behavior suggests the possibility of additional relaxation channels via energy transfer between the droplet cores and the surrounding gas.  

The coexistence of the self-bound and gaseous segments is further demonstrated by simulating the experimentally relevant protocol of TOF dynamics of initially harmonically trapped droplets.~Specifically, it is exemplified that the droplet cores remain intact upon trap release, while the gaseous fraction undergoes a characteristic expansion.~To interpret the latter, we analytically calculate the expansion rate of a gas governed by an effective single-component eGPE incorporating the logarithmic nonlinearity, thus extending previous hydrodynamic predictions based on mean-field models.~Our analytical estimates are again in very good agreement with the numerical findings of the coupled 2D eGPEs.~This complementary dynamical response provides a direct experimental signature of the coexistence of droplet and gaseous phases.  

Finally, we briefly discuss the interaction quench dynamics of the droplet-gas states.~This protocol reveals that the intrinsic density structure of quantum droplets can emulate a radial matter-wave Riemann-type problem.~The quench favors wave breaking at the droplet surface, giving rise to the spontaneous generation of nonlinear density excitations at the droplet-gas interface, which propagate inward through both droplet cores and outwards into the surrounding gaseous fragment.~The former, upon interfering at the droplet center, give rise to a density structure alternating between a peak and a depression.~On the other hand, the wavefronts developing within the gas segment are reminiscent of radially symmetric dispersive shock waves.~Interestingly, despite the propagation and interaction of the above-mentioned density excitations, the droplet largely retains its shape, manifesting the resilience of the self-bound structures against weak interaction perturbations. 

Our findings set the stage for several intriguing extensions, aiming to advance our understanding on the stability and dynamical processes of multicomponent quantum droplets.%
~First, it would be particularly interesting to explore the existence and stability of domain-wall droplet configurations for repulsive intercomponent interactions, where the competition between the ensuing droplets may lead to spatially segregated phases~\cite{englezos2025multicomponent}.~Another promising direction concerns the investigation of genuinely two-component bubble configurations~\cite{otajonov2026front}, whose single-component counterparts are already known to exist~\cite{katsimiga2023interactions,paredes}.~Moreover, the study of genuinely two-component vortex states and vortex lattices~\cite{tengstrand2019rotating,Gu_vortex_lattice,Yoifmmode_vortex_lattice}, especially in the presence of particle imbalance, is expected to reveal an enriched landscape of self-bound states with non-trivial topological properties and stability characteristics~\cite{lee2026numericalidentificationstationarystates}.%
~Another intriguing direction is the systematic identification and classification of the collective excitation branches of two-component droplets, with particular emphasis on their coupling to the unbound continuum modes of the surrounding gas and the interplay between droplet relaxation and self-evaporation processes.

Along these lines, exploring the dynamical formation and interactions of 2D dispersive shock waves through interaction quenches in two-component droplet settings, which may naturally realize matter-wave Riemann problems, is worth pursuing to uncover novel nonlinear patterns and dynamical instabilities.~Finally, extending the present considerations to 3D with the appropriate LHY contribution would enable the exploration of vortex-line structures, as in the single-component case~\cite{Dong_vortex_lines,dong2026stable}, and crucially, their spectral stability through the corresponding yet challenging BdG problem.~In this direction, extending our FreeFEM++ computational framework, which employs the symmetry-informed Newton method, to the 3D setting is expected to be pivotal for tackling the large-scale stationary and eigenvalue problems arising therein.~In this way, we will be able to offer new insights into the interplay between dimensionality, topology, and nonlinear excitations in higher-dimensional quantum droplets.

\section*{Acknowledgements}
This material is based upon work supported by, or in part by, the Army Research Laboratory and the Army Research Office under contract/grant number W911NF261A043.~E.G.C. thanks Chris Douglas (Duke University), Pierre Jolivet (Sorbonne Universit\'e), Georges Sadaka (University of Rouen), and Hannes Uecker (University of Oldenburg) for their invaluable support and for numerous discussions on FreeFEM++ and invariances of PDEs.~S.I.M. and E.G.C. also thank Panayotis Kevrekidis (UMass Amherst), Ricardo Carretero-Gonz\'alez (San Diego State University) and Garyfallia Katsimiga (Missouri University of Science and Technology) for  fruitful discussions on the topic of quantum droplets.

\appendix

\section{Computational methods}\label{subsec:numerics}

We seek stationary solutions $\phi_{j}(x,y)$ by introducing the standing-wave ansatz: $\psi_j(x,y,t)=\phi_j(x,y)\,e^{-i\mu_jt}$, where $\mu_{j}$ is the chemical potential of the $j$th component.~Let $n_j=|\phi_j|^2$ be the density of the $j$th component, with the total density of the system given by $n=n_{1}+n_{2}$.~Then the $\phi_{j}$'s satisfy
$\mathcal H_j\phi_j=\mu_j\phi_j$, where
\begin{subequations}
\begin{align}
\mathcal H_1&=-\tfrac12\nabla^2+V+M(n_1-\alpha n_2)+M\kappa_1\,n\ln n,\\
\mathcal H_2&=-\tfrac12\nabla^2+V-M\Big(\frac{n_1}{\alpha}-n_2\Big)+M\kappa_2\,n\ln n .
\end{align}
\label{eq:bdgd_H}
\end{subequations}

Our goal in this work is to identify droplet states by solving Eqs.~\eqref{eq:bdgd_H} numerically, study their spectral stability (see Sec.~\ref{subsec:stability}), and evolve them forward in time under suitable quenches and perturbations [Secs.~\ref{sec:TOF},~\ref{sec:int_quench}].~First, we compute steady states by employing Newton's method~\cite{kelley2003solving}.~To do so, we introduce the complex-valued two-component field and its real four-component representation: $\bm{\phi}=\left(\phi_{1},\phi_{2}\right)^{T}$ and $\bm{U}=\left(\phi_{1}^{R},\phi_{1}^{I},\phi_{2}^{R},\phi_{2}^{I}\right)^{T}$, respectively.~In this way, Eqs.~\eqref{eq:bdgd_H} are cast as a four-component real-valued residual, i.e., $\bm{R}\left(\bm{U},\bm{\mu}\right)$, where $\bm \mu=\left(\mu_{1},\mu_{2}\right)^{T}$ contains the chemical potentials (we omit the explicit form of $\bm R$ for brevity).~Subsequently, we ensure robust convergence of Newton's method by analyzing the continuous symmetries of the system~\cite{olver1993liegroupsbook} and incorporating suitable phase conditions to remove the degeneracy associated with the non-trivial nullspace (i.e., neutral directions) of the underlying Jacobian matrix~\cite{uecker_book}.

Indeed, for the corresponding problem defined on $\mathbb{R}^{2}$, Eqs.~\eqref{eq:bdgd_H} written in the complex formulation, possess the following four active symmetry generators for the single-hump solutions considered here\footnote{We note that the system is also invariant under continuous planar rotations.~However, for radially symmetric states, the corresponding infinitesimal generator (associated with the $z$-component of the angular momentum operator) vanishes identically; for non-radial states that break the continuous rotational symmetry, e.g., multi-hump states with only discrete rotational symmetry, it becomes an active neutral direction, see Ref.~\cite{chapman2026blowup2d}.}:  $\left(i\phi_{1},0\right)^{T},\,\left(0,i\phi_{2}\right)^{T},\,\left(\partial_{x}\phi_{1},\partial_{x}\phi_{2}\right)^{T}$, and $\left(\partial_{y}\phi_{1},\partial_{y}\phi_{2}\right)^{T}$.~The first two correspond to independent phase rotations of the $j=1,2$ components, while the latter two describe global translations of both components along the $x$- and $y$-directions, respectively.~The translational symmetries are global because the intercomponent coupling fixes the relative spatial configuration of the two components, with each component effectively creating a ``potential" for the other~\cite{charalampidis2015darkbright,charalampidis2016vortex}.~Consequently, only simultaneous translations of both components preserve a stationary bound configuration.~Turning now our focus to the real representations of the aforementioned symmetries, those are given by: 
{\small
\begin{align}
\bm{\eta}_{1}=
\begin{pmatrix}
-\phi_{1}^{I}\\ 
\phi_{1}^{R} \\ 0  \\0
\end{pmatrix},
\bm{\eta}_{2}=
\begin{pmatrix}
0\\
0\\
-\phi_{2}^{I}\\ 
\phi_{2}^{R}
\end{pmatrix},
\bm{\eta}_{3}=
\begin{pmatrix}
\partial_{x}\phi_{1}^{R}\\
\partial_{x}\phi_{1}^{I}\\
\partial_{x}\phi_{2}^{R}\\
\partial_{x}\phi_{2}^{I}
\end{pmatrix},
\bm{\eta}_{4}=
\begin{pmatrix}
\partial_{y}\phi_{1}^{R}\\
\partial_{y}\phi_{1}^{I}\\
\partial_{y}\phi_{2}^{R}\\
\partial_{y}\phi_{2}^{I}
\end{pmatrix}.
\end{align}
}
\par\noindent These four symmetry-generated directions span the symmetry-induced nullspace of the Jacobian of $\bm R$.~Moreover, they are associated with four zero eigenvalues, rendering the Jacobian singular or ill-conditioned upon discretization.~The latter is the case here as we consider a truncated domain instead of solving the problem in $\mathbb{R}^{2}$.

We overcome this issue by introducing four Lagrange multipliers, $\ell_{\nu}$ with $\nu=1,\dots,4$, and solving the augmented problem:
\begin{subequations}
\begin{align}
\bm{R}\left(\bm{U},\bm{\mu}\right)+\sum_{\nu=1}^{4}\ell_{\nu}\bm{\eta}_{\nu}\left(\bm{U}\right)=\bm{0},\\
\Phi_{\nu}(\bm{U})=
\langle{\bm{\eta}_{\nu}(\bm{T}),\bm{U}-\bm{T}\rangle}=0,
\end{align}
\label{eq:augmented_prob}
\end{subequations}
\par\noindent 
using Newton's method.~We note that the linearization of the coupled system in Eqs.~\eqref{eq:augmented_prob} yields an augmented linear system that is solved for the corrections to both the state variables and the Lagrange multipliers at each Newton iteration by means of the bordering algorithm~\cite{doi:10.1137/0904039}.~In Eqs.~\eqref{eq:augmented_prob}, $\bm{T}$ is a reference (or template) solution and $\Phi_{\nu}(\bm{U})$ are the phase conditions~\cite{rowley2000reconstruction}.~The latter are computed using the standard $L^{2}$ inner product.~Note that $\bm{\eta}_{\nu}(\bm{T})$ denotes the symmetry generator evaluated
at the reference solution $\bm{T}$ and is tangent to the corresponding group orbit at $\bm{T}$.~Intuitively, for a fixed reference solution $\bm{T}$, each phase condition defines a transverse slice through $\bm{T}$ that is orthogonal to $\bm{\eta}_{\nu}(\bm{T})$.~The intersection of the group orbit of $\bm{U}$ with the slice selects 
a unique representative along the corresponding symmetry direction.~Upon employing the above symmetry-informed Newton method, we restore robust convergence.~Importantly, the Lagrange multipliers are auxiliary variables introduced solely to regularize the Newton iterations and, hence, $\ell_{\nu}\equiv 0,\,\,\nu=1,\dots,4$ at a solution of the original problem in the continuum formulation.~Upon spatial discretization, their magnitudes depend on the discretization accuracy and provide an additional measure of numerical consistency.

The computed states presented in this work are obtained for fixed particle numbers
$(N_{1},N_{2})$ which allow us to determine the corresponding chemical potentials $\bm{\mu}$ as follows.~We add the two extra algebraic equations $N_{j}-\int|\phi_{j}|^{2}\,dxdy=0$ to Eqs.~\eqref{eq:augmented_prob} and solve simultaneously for the stationary fields, chemical potentials, and Lagrange multipliers.~We provide initial guesses to Newton's method using Gaussian-type profiles for the two components or, alternatively, stationary states obtained through the use of imaginary-time propagation~\cite{yang_book}.~Branches of solutions are then traced over particle numbers by employing continuation~\cite{kuznetsov_book,doedelbook,seydel_book}.

We have implemented the above symmetry-informed Newton framework both in MATLAB using centered, second-order accurate finite differences and in the open-source finite-element software FreeFEM++~\cite{hecht}.~On the one hand, the MATLAB implementation considers a uniform discretization of the computational domain $\mathcal{V}=(-L/2,L/2)^{2}$ with $L=300$, grid spacing $\Delta x=\Delta y=0.1$ and homogeneous Neumann boundary conditions (unless stated otherwise), i.e., $\partial{\phi_{j}^{R,I}}/\partial \bm{\eta}=0$ on $\partial \mathcal{V}$ with $\bm{\eta}$ representing the outward unit normal.~On the other hand, our FreeFEM++ implementation considers the same computational domain $\mathcal{V}$ and builds upon the recent toolbox of~\cite{SADAKA2025109378}.~The latter utilizes mesh adaptation, overlapping Schwarz domain decomposition, and MPI parallelization.~The present implementation, however, has been extended to incorporate and solve the bordered system discussed above.~Piecewise quadratic Lagrange (i.e., $P^2$) finite elements were used, and an excellent agreement was established between the two codes.~The use of mesh adaptivity is particularly important for the spectral stability computations, as it substantially reduces the number of degrees of freedom, hence rendering the stability problem computationally accessible, while retaining the spatial resolution required to accurately resolve the droplet states.%
~In fact, all the stability analysis results presented herein were obtained using the FreeFEM++ code.~Finally, the spatio-temporal dynamics of droplet states was performed in MATLAB using $L=600$ (to accommodate the expanding gaseous fraction), and the conventional four-stage, fourth-order accurate Runge-Kutta method with $\Delta t=10^{-3}$.

\section{Effect of the box length and boundary conditions}\label{sec:Box}

In the main text, we used a fixed finite domain and imposed homogeneous Neumann boundary conditions.
~Here, we examine the dependence of the stationary droplet-gas waveforms on the box length and the imposed boundary conditions, with particular emphasis on the density of the gaseous fraction.~This study is of particular interest for future experiments, since tuning the spatial extent of box confinement provides a means of controlling the amplitude of the gaseous segment, which is typically low, and hence may facilitate its experimental detection.
~As a representative particle-imbalanced mixture, we employ the setting with $N_1=1000$, $N_2=500$ atoms and fixed interaction parameters $\kappa_1=0.01$ and $\kappa_2=0.02$ corresponding to $\alpha \simeq 0.707$. 

\begin{figure}[t!]
\centering
\includegraphics[width=0.93\linewidth]{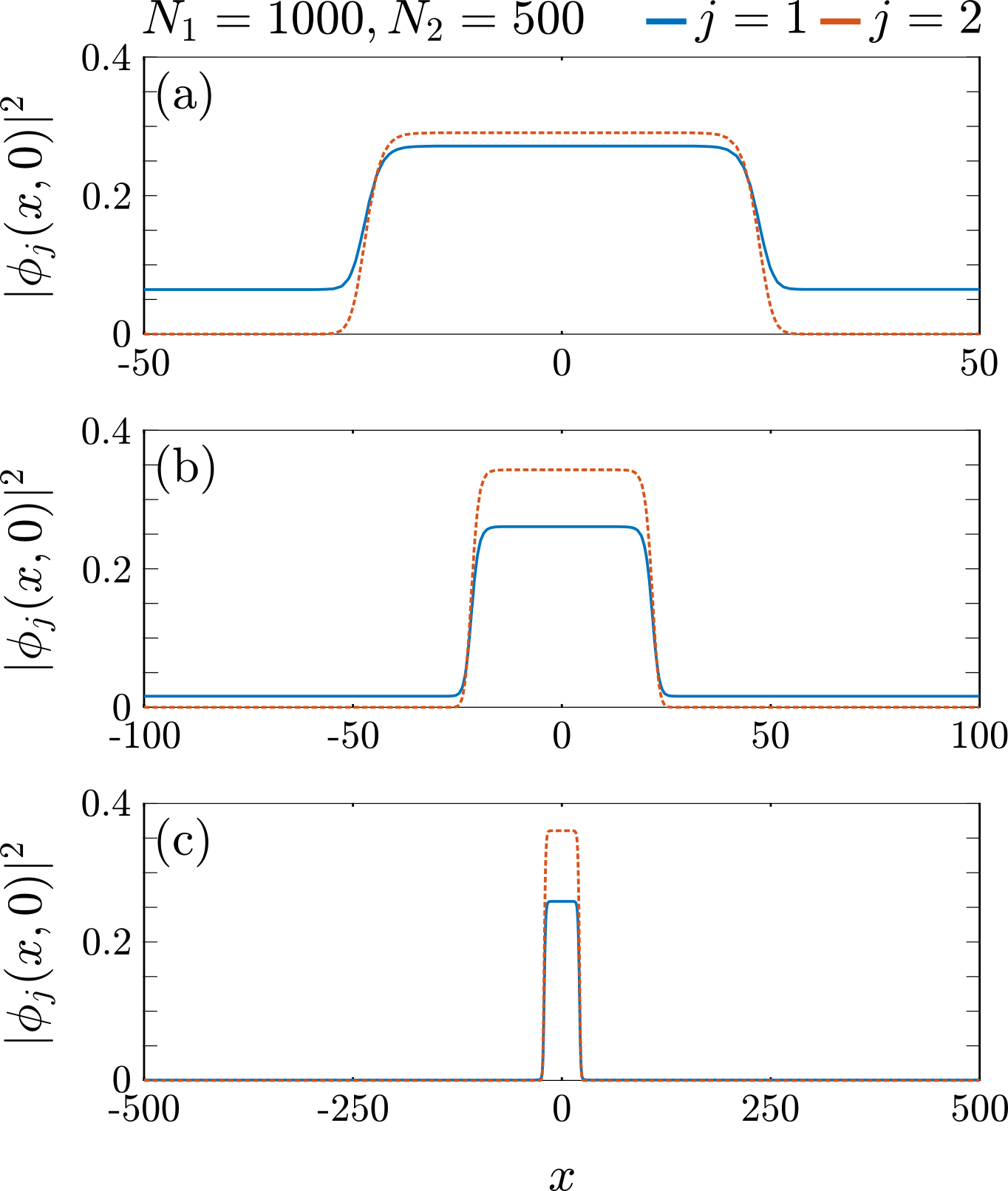}
\caption{Dependence of the droplet-gas stationary state with ($N_1=1000$, $N_2=500$) and ($\kappa_1=0.01$, $\kappa_2=0.02$) on the box size under Neumann boundary conditions.%
~The density profiles of both components, $\abs{\phi_j(x,0)}^2$, are shown for different box lengths (a) $L=100$, (b) $L=200$, and (c) $L=1000$.%
~Increasing the box size, predominantly suppresses the density of the gaseous fragment 
in line with Eq.~\eqref{Eq:Gas_density_1}.%
~This, accordingly, influences the droplet core whose amplitude decreases (increases) in the first (second) component with respect to $L$, while the spatial extent of both droplet cores shrinks. For instance, the droplet plateau density changes with $L$, from $\abs{\phi_1}^2 \approx 0.27$, $\abs{\phi_2}^2 \approx 0.29$ in panel (a) to $\abs{\phi_1}^2 \approx 0.251$, $\abs{\phi_2}^2  \approx 0.355$ in panel (c) where they approach their flat-top saturation value [Eqs.~(\ref{Eq:Sat_densities})].}
\label{fig:box_dep_hom}
\end{figure}

Figure~\ref{fig:box_dep_hom} presents cross sections of the corresponding density profiles of both components, namely $|\phi_j(x,0)|^2$, for different domain lengths $L$ using Neumann boundary conditions as in the main text.~It becomes evident that increasing $L$ yields a reduced density amplitude of the gaseous fragment of the first (majority) component.~Indeed, as discussed in the main text, the excess atoms $ N_1-N_1^c$ populate the gaseous fragment, which extends across the available spatial domain 
outside the droplet core.%
~Accordingly, the density of the gas segment is approximately given by Eq.~\eqref{Eq:Gas_density_1}.%
~In the case of exceedingly large box lengths, i.e. $L \gg \sqrt{N_2/n_2^s}$, the gas density decreases as $n_1^g \propto L^{-2}$.~This estimate is in accordance with our computations which predict that the  density amplitude of the gas fragment decreases by approximately two orders of magnitude, namely from $n_1^g\approx 0.06$ to $n_1^g \approx 0.0006$, for increasing the box length from $L=100$ to $L=1000$  [Figs.~\ref{fig:box_dep_hom}(a), (c)].

\begin{figure}[t!]
\centering
\includegraphics[width=0.93\linewidth]{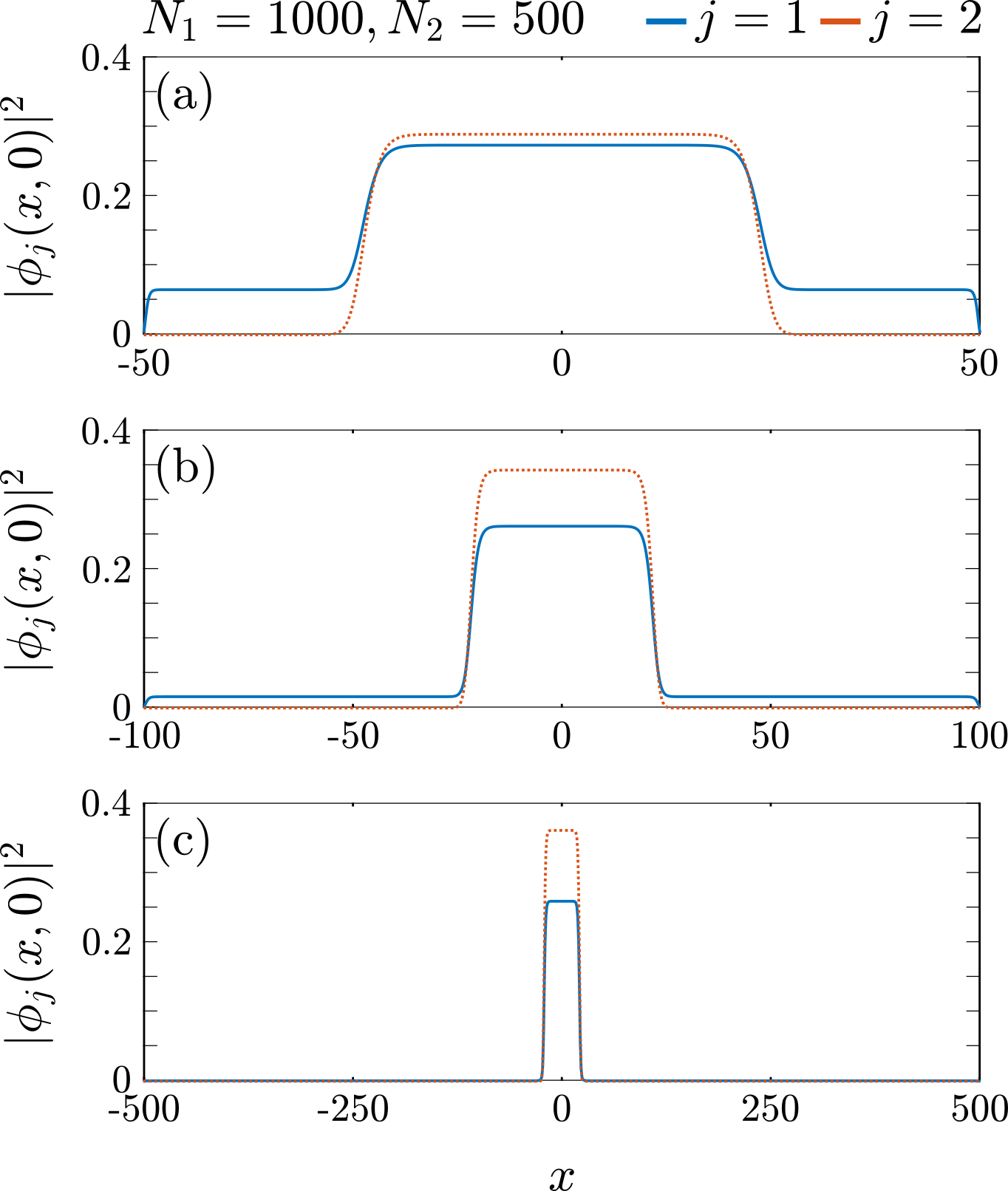}
\caption{Density profiles, $\abs{\phi_j(x,0)}^2$, of the stationary droplet-gas configuration shown in Fig.~\ref{fig:box_dep_hom}, now under Dirichlet boundary conditions for box lengths (a) $L=100$, (b) $L=200$ and (c) $L=1000$.~A direct comparison with Fig.~\ref{fig:box_dep_hom} shows that the density distributions of both components are almost independent of the boundary conditions, except in the vicinity of the box edges, where the density of the gaseous fragment vanishes.~This difference becomes less pronounced with increasing $L$ due to the suppression of the gaseous segment. 
Hence, the shape of the droplet-gas configuration is predominantly determined by the box size rather than by the imposed boundary conditions.}
\label{fig:box_dep_dirichl}
\end{figure}

Furthermore, the box length also affects the density of the droplet cores, see Figs.~\ref{fig:box_dep_hom}(a)-(c).~This is traced back to the fact that modifications of the gaseous fragment due to varying $L$ essentially alter the chemical potential of the majority component.~For instance, we observe that a larger $L$ results in a reduction of the plateau density of the majority (first) component and an increase of the second (minority) component [Figs.~\ref{fig:box_dep_hom}(a)(c)].~In this way, the flat-top densities of the droplet cores progressively approach, for larger $L$, their analytical saturation values, namely $ n_1^s \approx 0.251$ and $ n_2^s \approx 0.355$ [see also Eq.~\eqref{Eq:Sat_densities} in Sec.~\ref{sec:EGPE}],
thereby recovering the density-locking condition $\abs{\phi_1}^2/\abs{\phi_2}^2=\alpha$.%
~Simultaneously, the spatial extent of the droplet cores becomes slightly smaller due to particle number conservation.
Overall, it becomes clear that a smaller domain size of the confinement favors an  enhanced gaseous fragment which may facilitate its experimental observation. 

To assess the impact of the employed boundary conditions, we show the numerically computed densities in Fig.~\ref{fig:box_dep_dirichl} for the same setting as in Fig.~\ref{fig:box_dep_hom} but now enforcing homogeneous Dirichlet boundary conditions, i.e., $\phi_{j}^{R,I}=0$ on $\partial \mathcal{V}$.~Recall that the latter can be experimentally engineered by using the technique of digital micromirror devices~\cite{navon2021quantum,PRXhung}.~As can be seen, the density profiles of both components do not practically depend on the boundary conditions except in the vicinity of the box edges, where the gas density vanishes due to Dirichlet boundary conditions in Fig.~\ref{fig:box_dep_dirichl}.~However, even this deviation gradually disappears for increasing $L$ since in this case the gas segment is suppressed and naturally pure droplet states are self-sustained and do not depend on the box length given that the latter is sufficiently large to accommodate them~\cite{petrov2016ultradilute}.%
~Hence, we can infer that the density shape of the mixed droplet-gas configurations is dictated by the length scale of the box confinement rather than the choice of the boundary conditions.

\section{Bogoliubov-de Gennes eigenvalue problem}\label{sec:BdG}

For completeness, we provide the explicit matrix elements of the ensuing BdG eigenvalue problem employed in Sec.~\ref{subsec:stability} to quantify the spectral stability of the 2D two-component droplet configurations.~Substituting the perturbation ansatz given by Eq.~\eqref{eq:Bdg_ansatz} into the time-dependent coupled set of eGPEs [see Eqs.~(\ref{eq:egpe_dimless})] and retaining terms up to first-order in $\varepsilon$, yields the following eigenvalue problem 
\begin{equation}
\mathcal L\,\Psi=\Omega\,\Psi,\qquad\Omega\coloneqq i\lambda, 
\label{eq:bdgd_eig}
\end{equation}
where $\boldsymbol{\Psi}=(u_1,v_1,u_2,v_2)^{\mathrm T}$ signifies the eigenvector containing the Bogoliubov mode amplitudes. 
Also, the linearization operator $\mathcal{L}$ takes the matrix form 
\begin{equation}
\mathcal L=\begin{pmatrix}
A_{11}&A_{12}&A_{13}&A_{14}\\
-A_{12}^*&-A_{11}&-A_{14}^*&-A_{13}^*\\
A_{31}&A_{32}&A_{33}&A_{34}\\
-A_{32}^*&-A_{31}^*&-A_{34}^*&-A_{33}
\end{pmatrix},
\label{eq:bdgd_matrix}
\end{equation}
with the individual matrix elements 
\begin{subequations}
\begin{align}
A_{11}&=-\tfrac12\nabla^2+V-\mu_1\nonumber\\
&\quad+M\big[2n_1-\alpha n_2+\kappa_1\,n\ln n+\kappa_1\Lambda\,n_1\big],\\
A_{12}&=M\big(1+\kappa_1\Lambda\big)\,\phi_1^2,\\
A_{13}&=M\big(\kappa_1\Lambda-\alpha\big)\,\phi_1\phi_2^*,\\
A_{14}&=M\big(\kappa_1\Lambda-\alpha\big)\,\phi_1\phi_2,\\
A_{31}&=M\big(\kappa_2\Lambda-1/\alpha\big)\,\phi_1^*\phi_2,\\
A_{32}&=M\big(\kappa_2\Lambda-1/\alpha\big)\,\phi_1\phi_2,\\
A_{33}&=-\tfrac12\nabla^2+V-\mu_2\nonumber\\
&\quad+M\big[2n_2-n_1/\alpha+\kappa_2\,n\ln n+\kappa_2\Lambda\,n_2\big],\\
A_{34}&=M\big(1+\kappa_2\Lambda\big)\,\phi_2^2.
\end{align}
\label{eq:bdgd_elements}
\end{subequations}
\par\noindent
Recall that in the above expressions, $n_j=|\phi_j|^2$ represents the density of 
the $j$th component with the total density given by $n=n_1+n_2$ and $\Lambda=1+\ln(n)$.~All these quantities refer to the respective stationary state.%
~Interestingly, the diagonal elements $A_{11}$, $A_{33}$ incorporate the single-particle operators and the respective interaction contributions, whilst the off-diagonal elements describe the coupling between the Bogoliubov mode amplitudes within and between the two components.

\section{Expansion of the gas fragment}\label{sec:hydro}
To derive an analytical expression for the expansion rate of the gas fragment, we start from the hydrodynamic formulation of the reduced single-component 2D eGPE, retaining also the logarithmic nonlinearity, see also Eq.~\eqref{eq:reduced_single_comp}.~Employing the Madelung transformation~\cite{Madelung_quantum_1927}, the wavefunction pertaining to the gas fragment of the $j$th component is decomposed according to $\psi_j^g = \sqrt{n_j^g} e^{i S_j^g}$, where $n_j^g$ is the gas density, and $S_j^g$ is the phase.~For simplicity, in the following, we drop the subscripts and superscripts from the density, phase, and interaction strength.~Upon plugging the Madelung transformation 
into Eq.~\eqref{eq:reduced_single_comp}, we arrive at the following hydrodynamic equations,
\begin{subequations}
\begin{align}
    \partial_tn+\nabla\!\cdot(n\mathbf v)&=0, \label{eq:cont} \\
    \partial_t\mathbf v+(\mathbf v\!\cdot\!\nabla)\mathbf v&=-\nabla\big[\mu(n)+V\big]
+\nabla\!\Big(\frac{\nabla^2\sqrt n}{2\sqrt n}\Big),  \label{eq:A_euler} \\
\mu(n)&=M\,[n+\kappa\,n\ln(n)],
\end{align}
\end{subequations}
where $\mathbf{v} \equiv \nabla S$ is the superfluid velocity.~The first (second) equation refers to the continuity (Euler) equation, and $\mu(n)$ is the local chemical potential.

At the ground state level the density of the gas segment can be approximated to a good degree with a Thomas-Fermi profile [see also Fig.~\ref{fig:chemical_pot}(c), (d)].~We can therefore neglect the quantum pressure term appearing at the end of Eq.~\eqref{eq:A_euler}.~At $t=0$ the stationary density profile, $n_0$, is determined by the condition, $\nabla \mu_0 = -\nabla V = -\omega^2 \mathbf{r} $, $\mu_0 = \mu(n_0)$. Note that this yields a modified Thomas-Fermi profile due to the presence of the logarithmic nonlinearity.

After the trap release, $V=0$, we assume that the gas density undergoes a dilation that can be accounted for by the following rescaling~\cite{kagan1996evolution,Castin_Bose_1996},
\begin{subequations}
\begin{eqnarray}
     n(\mathbf{r},t) & = &  b^{-2}(t) n_0 \left( \boldsymbol{\rho},0 \right), \quad \boldsymbol{\rho} \equiv \frac{\mathbf{r}}{b(t)}, \label{eq:scaling} \\
     \mathbf{v}  &=&  \mathbf{r} \frac{\dot{b}}{b}.
\end{eqnarray}
\end{subequations}
At $t=0$ we recover the ground state density and velocity profile, by imposing, $b(0)=1$ and $\dot{b}(0)=0$.~Plugging this ansatz into Eq.~\eqref{eq:A_euler}, we arrive at the following expression for the left-hand side, $\partial_t\mathbf v+(\mathbf v\!\cdot\!\nabla)\mathbf v=(\ddot b/b)\,\mathbf r=\ddot b\,\boldsymbol\rho$. The right hand-side is easily evaluated by employing the chain rule, $\nabla_{\mathbf{r}} = b^{-1} \nabla_{\boldsymbol{\rho}}$.~Combining the terms we arrive to
\begin{equation}
\ddot b\,\boldsymbol\rho=\frac{1}{b^{3}}\Big[-\nabla_{\boldsymbol{\rho}} \mu_0
+2M\kappa\ln b\;\nabla_{\!\boldsymbol{\rho}}n_0\Big].
\label{eq:A_pointwise}
\end{equation}

The first term on the right-hand side is identical to the equilibrium condition, i.e. $\nabla_{\boldsymbol{\rho} } \mu_0 = -\omega^2 \boldsymbol{\rho} $, since it is evaluated within the expanding frame, $\boldsymbol{\rho}$.~On the other hand, the second term on the right-hand side of Eq.~\eqref{eq:A_pointwise} has a non-trivial dependence on the spatial coordinates, since $n_0$ is a modified Thomas-Fermi profile.~
To circumvent this issue, we take the dot product on both sides of the equation with $n_0\boldsymbol{\rho}$ and integrate, resulting in 
\begin{equation}
\ddot b\,R_2=\frac{1}{b^{3}}\Big[\omega^2R_2
+2M\kappa\ln b\int n_0\,\boldsymbol\rho\!\cdot\!\nabla_{\!\rho}n_0\,d\boldsymbol{\rho}\Big],
\end{equation}
where $R_2 \coloneqq \int d\boldsymbol{\rho} ~\boldsymbol{\rho}^2 n_0$.
Using $n_0\nabla_{\!\boldsymbol{\rho}}n_0=\tfrac12\nabla_{\!\boldsymbol{\rho}}(n_0^2)$, vector calculus identities and Gauss theorem, we arrive at 
\begin{equation}
\int n_0\,\boldsymbol\rho\!\cdot\!\nabla_{\!\boldsymbol{\rho}}n_0\,d\boldsymbol{\rho}
=\frac{1}{2}\int\boldsymbol\rho\!\cdot\!\nabla_{\!\boldsymbol{\rho}}(n_0^2)\,d\boldsymbol{\rho}
=-\int n_0^2\,d\boldsymbol{\rho} \equiv-I_2.
\end{equation}
Therefore, the following rate equation for the scaling parameter of the density of the gas fragment is derived,
\begin{equation}
\ddot b=\frac{\omega^2}{b^{3}}\big(1-\gamma_c\ln b\big),
\quad
\gamma_c \equiv \frac{2M\kappa I_2}{\omega^2R_2}.
\label{eq:A_result}
\end{equation}
This is a generalization of the well-known rate equation $\ddot{b} = \omega^2 b^{-3}$ pertaining to an expanding 2D Bose gas~\cite{Dalfovo_BEC}.

\bibliographystyle{apsrev4-1}
\bibliography{reference.bib}

\end{document}